\documentclass[runningheads]{llncs}
\usepackage[T1]{fontenc}
\usepackage{graphicx}
\usepackage{xspace}
\usepackage{bm}
\usepackage{amsfonts}
\usepackage{amsmath}
\usepackage{empheq}
\usepackage{amssymb}
\usepackage{mathtools}
\usepackage{stmaryrd}
\usepackage{xcolor}
\usepackage{subcaption}
\usepackage{float}
\usepackage{hyperref}
\usepackage{dlogic}
\usepackage{wrapfig}
\usepackage{booktabs}

\begin{document}
\title{Complete Semialgebraic Invariance Axiomatization: Topological Properties}
\titlerunning{Complete Semialgebraic Invariance Axiomatization}
%
\author{Promit Panja\orcidID{0009-0004-5340-4663} \and
Andr\'{e} Platzer\orcidID{0000-0001-7238-5710}}
%
\authorrunning{P. Panja, A. Platzer}
%
\institute{
Department of Informatics, Karlsruhe Institute of Technology, Karlsruhe, Germany\\
\email{\{promit.panja,platzer\}@kit.edu}}
%
\maketitle              

\begin{abstract}

We give a new \emph{complete} axiomatization of semialgebraic invariants of ordinary 
differential equations (ODEs) in differential dynamic logic (\dL) that is based 
on syntactical characterizations of \emph{local egress}. This new axiomatization makes 
it possible to syntactically simplify and decide certain parts of the arithmetic, 
which makes ODE invariance proofs more efficient. We systematically build intuition 
behind the local egress-based axiomatization leading up to the completeness result. 
At a high-level, \emph{local egress} characterizes all the states from where the ODE 
flow cannot progress without violating a semialgebraic condition. The completeness 
proofs of the resulting axiom and proof rule are derived syntactically using the 
sound axioms of \dL. Further, we exploit the topological properties of local egress, 
enabling simple syntactic arithmetic reasoning and resulting in efficient ODE invariance 
proofs. These efficiency gains are put into practice with an implementation of the 
presented axiomatization in the theorem prover \keymaera, along with a set of experiments.

\keywords{ordinary differential equations \and semialgebraic invariance \and local egress
\and axiomatization \and differential dynamic logic.}
\end{abstract}

\section{Introduction}

Cyber-physical systems (CPSs) combine physical processes with computer control, 
and serve as the backbone to modern society \cite{Platzer18,alur2015principles}. Consequently, 
it is of major interest to formally verify properties of CPSs, especially the 
ones that are safety-critical. Hybrid systems have served as the go-to 
mathematical model for CPS analysis, primarily because of their ability to model 
the interplay between \emph{discrete} and \emph{continuous dynamics} \cite{Platzer18,Platzer10,lygeros2008hybrid}. 
Hence, any formal verification efforts of such systems involve verifying 
properties of continuous dynamics.

This paper studies deductive verification of semialgebraic invariants of continuous 
dynamical systems modeled by ordinary differential equations (ODEs), which is the core part of verifying cyber-physical systems.
Invariance of semialgebraic sets along (polynomial) ordinary differential equations is decidable by proof in differential dynamic logic (\dL) \cite{DBLP:journals/jacm/PlatzerT20}, where a proof can be constructed if and only if the semialgebraic set is an invariant and a disproof can be constructed if and only if it is not.
Prior constructions are based on logical progress properties characterizing in arithmetic the exact conditions under which the flow of a differential equation can make progress within a region.

In this paper, instead, the invariance of semialgebraic sets along (polynomial) differential equations is characterized via local egress properties characterizing in arithmetic the exact conditions under which the flow of an ODE will immediately leave a semialgebraic set.
This gives a complete proof rule for differential equation invariance syntactically derived in \dL's axiomatization.
The intuition is that this invariance by anti-departure proof rule shows that there is no state inside the invariant that locally leaves it and no state outside the invariant that locally came from within.

\subsubsection{Contributions.} The main contributions of this paper are as follows:
\begin{enumerate}
  \item We give a new complete axiomatization of semialgebraic invariance of polynomial 
  ODEs in differential dynamic logic (\dL).
  \item We give a new syntactic characterization called \emph{local egress}, which is also shown to be \emph{complete}.
  \item We show the resulting \emph{complete} axiom \lref{ax:SAD} and proof rule \lref{pr:sAD} are \emph{derived syntactically} 
  using the sound axioms of \dL, enabling not just proofs, but also disproofs.
  \item It is further illustrated, how local egress allows exploiting certain topological properties, enabling 
  syntactic simplification and deciding corresponding parts of the arithmetic, resulting 
  in efficient ODE invariance proofs.
\end{enumerate}

\section{Related Work}

Verifying invariance of sets under the flow of ODEs has been a central topic in 
both control theory and formal verification \cite{blanchini1999set,DBLP:journals/jacm/PlatzerT20,taly2009deductive,DBLP:journals/cl/GhorbalSP17}. 
From the control theoretic perspective \emph{positive invariance} has been studied 
extensively for a long time \cite{blanchini1999set}. More recently, 
Clark \emph{et al.} \cite{clark2024semi} gave a semialgebraic framework for verifying 
control barrier functions.

In the realm of formal verification, considerable amount of work has been pursued 
in verifying invariance of sets. First introduced by Prajna \emph{et al.} \cite{prajna2004safety}, 
and later generalized to vectorial case by Sogokon \emph{et al.} \cite{DBLP:conf/fm/SogokonGTP18}, 
barrier certificates have served as a go-to technique for verifying invariance of 
closed sets. On the logical end, Taly \emph{et al.} \cite{taly2009deductive} and 
Ghorbal \emph{et al.} \cite{DBLP:journals/cl/GhorbalSP17} have shown invariance of 
sets can be proven using a hierarchy of sound but incomplete proof rules. Ghorbal 
and Platzer \cite{DBLP:conf/tacas/GhorbalP14} have presented a complete characterization 
for proving \emph{algebraic} invariants using \emph{differential radical invariants}. 
Liu \emph{et al.} \cite{liu2011computing} first proved \emph{semialgebraic} 
invariants of polynomial ODEs as decidable. Platzer and 
Tan \cite{DBLP:conf/lics/PlatzerT18} have given a complete axiomatization of \emph{algebraic} 
and \emph{semialgebraic} invariants using the idea of \emph{local progress} 
in the logic \dL, and later generalized it to \emph{analytic} and \emph{semianalytic} 
invariants with Noetherian functions \cite{DBLP:journals/jacm/PlatzerT20}.

Recently, Ghorbal and Sogokon \cite{DBLP:journals/jsc/GhorbalS22} gave a new complete 
method for checking invariance of semialgebraic sets based on the idea of \emph{exit sets}. 
Exit sets themselves aren't new, originally developed by Conley \cite{conley1978isolated}, 
as part of the Conley index theory; a theory in algebraic topology for studying 
isolated invariant sets in dynamical systems \cite{mischaikow2006conley}. In logic, 
a similar idea of \emph{exit formulas} have been utilized by Hellwig \emph{et al.} \cite{DBLP:conf/cade/HellwigP25} 
for the logical analysis of differential-algebraic programs (DAPs) in differential-algebraic 
dynamic logic (\textsf{dAL}).
Our approach differs from other complementary work in key ways:
\begin{itemize}
  \item Unlike \cite{DBLP:journals/jsc/GhorbalS22}, our results are fully axiomatic, 
  derived syntactically in \dL's sound proof calculus, including the completeness proofs.
  \item Unlike the numerical approaches \cite{clark2024semi,prajna2004safety,DBLP:conf/fm/SogokonGTP18}, 
  our work is symbolic and axiomatic, which when implemented in a theorem prover, 
  does not suffer from floating-point numerical computation errors. Moreover, we also give completeness results, which 
  \cite{clark2024semi,prajna2004safety,DBLP:conf/fm/SogokonGTP18} do not.
  \item Unlike \cite{taly2009deductive,DBLP:journals/cl/GhorbalSP17}, the proof 
  rule and axiom developed in this paper are not just sound but also complete.
  \item Unlike \cite{DBLP:conf/lics/PlatzerT18,DBLP:journals/jacm/PlatzerT20}, our 
  characterization of semialgebraic invariance enables syntactically deciding certain 
  arithmetic, making the ODE invariance proofs overall more efficient.
  \item Our local egress characterization is more general for studying ODE solutions, 
  unlike the exit formulas in \cite{DBLP:conf/cade/HellwigP25}, which were used to 
  study behaviors of differential-algebraic equations. 
\end{itemize}

\section{Background: Differential Dynamic Logic}

In this section we briefly review differential dynamic logic (\dL), a logic for 
modeling and proving hybrid systems. Here we only focus on the \emph{continuous} fragment 
of \dL, while recalling its associated syntax and semantics. A detailed 
exposition of the logic, including its discrete fragment,  can be found elsewhere 
\cite{DBLP:journals/jar/Platzer17,Platzer18}.
\vspace{-10pt}
\subsection{Syntax}
\subsubsection{Terms.}
The \emph{term language} of \dL follows the following grammar, where 
$x \in \vars$ is a variable in the set of all variables $\vars$, and $c \in \Q$ is 
a rational constant:
\[
  p, q \hspace{0.25em} ::= \hspace{0.25em} x \hspace{0.25em} | \hspace{0.25em} c \hspace{0.25em}
  | \hspace{0.25em} p + q \hspace{0.25em} | \hspace{0.25em} p \cdot q \hspace{0.25em} 
  | \hspace{0.25em} (p)'.
\]

The terms in the term language correspond to polynomials, over the 
variables $x$, where $x = (x_{1}, \dots, x_{n})$ is a vector of variables. 
The term language also includes \textit{differential terms} $(p)'$, which 
allow reasoning about derivatives locally, along the evolution of an associated 
\emph{ordinary differential equation} (ODE) \cite{DBLP:journals/jacm/PlatzerT20,DBLP:journals/jar/Platzer17}.
The differential of a term $p$ is defined as follows: 
\begin{equation*}
    (p)' \defeq \sum_{i=1}^{n} \frac{\partial p}{\partial x_{i}} \cdot x'_{i} \hspace{3em}
    \Lie{f(x)}{p} \defeq \sum_{i=1}^{n} \frac{\partial p}{\partial x_{i}} \cdot f_{i}(x).
\end{equation*}

Observe that the differential of a term $p$ coincides with its Lie derivative along 
an ODE $x' = f(x)$ when following the chain rule. 
We use the above representation of Lie derivative $\Lie{f(x)}{p}$ as an operator 
and use $\dot{p}$ as the Lie derivative of a term $p$ for brevity when the context 
of the ODE is clear. Similarly, $\dot{p}^{(i)}$ is the $i$-th Lie derivative of 
a term $p$, which is obtained by recursively applying the Lie derivative 
operator.

\subsubsection{Formulas.}
The \emph{formulas} of \dL are defined by the following grammar, where $\sim \hspace{0.3em} \in \{>, \geq, =\}$ 
is a comparison operator and $\alpha$ is a \emph{continuous program} (more generally, a hybrid program \cite{DBLP:journals/jar/Platzer17,Platzer18}):
\[
  P, Q \hspace{0.25em} ::= \hspace{0.25em} p \sim q \hspace{0.25em} | \hspace{0.25em} 
  \neg P \hspace{0.25em} | \hspace{0.25em} P \Land Q \hspace{0.25em} | \hspace{0.25em} 
  P \Lor Q \hspace{0.25em} | \hspace{0.25em} \forall x P \hspace{0.25em} | 
  \hspace{0.25em} \exists x P \hspace{0.25em} | \hspace{0.25em} \fBox[\alpha][P] 
  \hspace{0.25em} | \hspace{0.25em} \fDia[\alpha][P].
\]
This grammar extends the standard first-order logic over real arithmetic 
($\text{FOL}_{\mathbb{R}}$) with the box 
$\fBox[\alpha][P]$ and the diamond $\fDia[\alpha][P]$ modalities which express 
that \emph{all} or \emph{some} runs of the continuous program $\alpha$ satisfy 
$P$, respectively.

As mentioned before, this paper focuses on the \emph{continuous} fragment 
of hybrid programs, i.e., $\alpha$ is a \emph{continuous program}:
\[\alpha ::= \ode{x}{f(x)}[Q] \mid \cdots\]
\begin{wrapfigure}{r}{0.35\textwidth}
  \centering
  \vspace{-25pt}
  \includegraphics[width=0.33\textwidth]{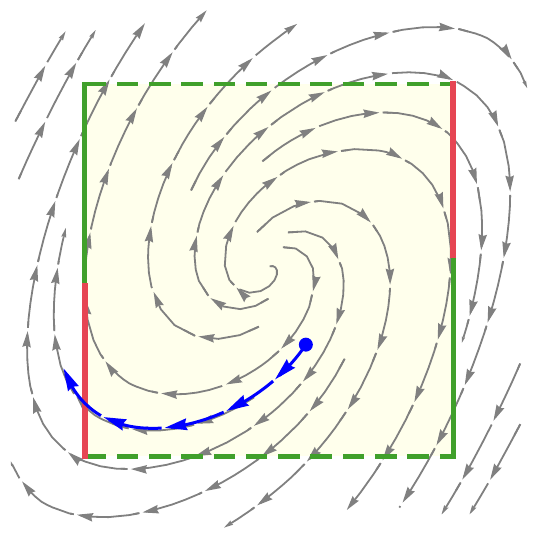}
  \vspace{-12pt}
  \caption{One of the solutions of $\alpha_{e}$ (in \blue{blue}) leaves the 
  half-open region $R$ from the left segment (solid \textcolor{CatMaroonLatte}{red}) 
  on the closed boundary.}
  \label{fig:example-1}
  \vspace{-28pt}
\end{wrapfigure}

Here $x' = f(x)$ is an $n$-dimensional system of autonomous\footnote{Here 
autonomous means, the ODE $x' = f(x)$ is independent of time, i.e., $f(x)$ is a 
function of only the state variables $x$. Non-autonomous ODEs can be made 
autonomous by adding the ODE $t' = 1$ for the explicit time variable $t$.} 
ordinary differential equations (ODEs), with 
$x' = (x'_{1}, \dots, x'_{n})$ and $f(x) = (f_{1}(x), \dots, f_{n}(x))$. The LHS 
$x'_{i}$ is the time derivative of the variable $x_{i}$ and the RHS $f_{i}(x)$ is 
a polynomial over variables $x$. All ODEs presented in this paper have polynomial RHS, 
and are hence locally Lipschitz continuous with unique solutions \cite{walter2013ordinary}.
The \emph{semialgebraic} formula $Q$ is the evolution domain constraint which 
specifies the set of states in which the ODE is allowed to evolve continuously; 
and the ODE is written as $x' = f(x)$ when the domain constraint $Q \equiv true$.
\begin{example}\label{example}
  For the following system of ODEs consider the half-open region $R \defequiv u \geq -1 \Land u \leq 1 \Land v > -1 \Land v < 1$.
  \begin{align}
    \alpha_{e} \defequiv u' = v + \frac{u}{4}(1 - u^{2}), \ v' = -u + \frac{1}{5}(4v - u^{3})
  \end{align}
\end{example}

We will be using Example~\ref{example} as the running example throughout this paper. 
Notice that $R$ is \emph{not} an invariant for the system $\alpha_{e}$, which 
can also be seen from Figure~\ref{fig:example-1}, where solutions leave $R$ either 
from its open boundary (dashed \textcolor{CatGreenLatte}{green}) or segments 
(solid \textcolor{CatMaroonLatte}{red}) on its closed boundary.

\subsection{Semantics}

States $\omega: \vars \to \real$ assign a real value to each variable 
in $\vars$. For a term $p$ and state $\omega \in \States$, where $\States \subseteq \R^{n}$ denotes 
the set of all states, the semantics $\omega\sem{p}$ is the real value of $p$ 
evaluated at $\omega$. For a formula $P$, the semantics $\sem{P} \subseteq \States$
is the set of states in which $P$ holds. First-order connectives have their usual 
semantics, e.g., $\sem{P \Land Q} = \sem{P} \cap \sem{Q}$.

Semantics of ODEs\footnote{Additional information on the \dL semantics of ODEs without the modal 
operators can be found elsewhere \cite{DBLP:journals/jar/Platzer17,Platzer18,DBLP:journals/jacm/PlatzerT20}.}, 
under the two modalities are defined as follows.
For a state $\omega \in \States$, let $\varphi: [0, T) \to \States$ (for some $0 < T \leq \infty$), 
be the unique, right maximal solution \cite{walter2013ordinary} to the ODE $x' = f(x)$ 
with initial value $\varphi(0) = \omega$:
\begin{align*}
  \omega \in \sem{\fBox[\ode{x}{f(x)}[Q]][P]} &\text{ iff for all } 0 \leq t < T \text{ such that:} \\
  &\varphi(\zeta) \in \sem{Q} \text{ and } \varphi(t) \in \sem{P} \text{ for all } 0 \leq \zeta \leq t \\
  \omega \in \sem{\fDia[\ode{x}{f(x)}[Q]][P]} &\text{ iff there exists } 0 \leq t < T \text{ such that:} \\
  &\varphi(\zeta) \in \sem{Q} \text{ and } \varphi(t) \in \sem{P} \text{ for all } 0 \leq \zeta \leq t
\end{align*}
The semantics informally mean, the formula $\fBox[\ode{x}{f(x)}[Q]][P]$ is true in the initial 
state $\omega$ if \emph{all} states reached by the solution of the ODE from $\omega$ 
satisfy the post-condition $P$ while staying in the domain constraint $Q$. Similarly, 
the dual $\fDia[\ode{x}{f(x)}[Q]][P]$ is true in the initial state $\omega$ if 
\emph{some} state is reached by the solution of the ODE which satisfies the 
post-condition $P$ while staying in the domain constraint $Q$.

\subsection{Proof Calculus}

The \dL proof calculus enables deductive verification of continuous and 
hybrid dynamical systems via compositional reasoning principles of hybrid 
programs utilizing the sound axioms and proof rules of \dL 
\cite{DBLP:journals/jar/Platzer17,Platzer18}. All derivations use classical 
sequent calculus with standard rules for logical connectives and sequents. A sequent 
is of the form $\Gamma \vdash \phi$ with the semantics $(\bigwedge_{\psi \in \Gamma}\psi) \to \phi$, 
and is valid iff the formula is valid. Completed proof branches are marked with $*$. 
Since first-order real arithmetic is decidable \cite{bochnak2013real}, we assume 
access to a decision procedure and mark steps justified by real arithmetic with \lref{Real}. 
An axiom is \emph{sound} iff all its instances are valid. A proof rule is \emph{sound} if 
validity of all its \emph{premises} (above the rule bar) implies the validity of 
its \emph{conclusion} (below the rule bar). Axioms and proof rules are derivable 
if they can be obtained from sound \dL axioms and proof rules. 
The soundness of the base \dL axiomatization then guarantees the soundness of all 
derived axioms and proof rules \cite{DBLP:journals/jar/Platzer17,DBLP:journals/jacm/PlatzerT20,Platzer18}. 
An overview of the base \dL axioms and proof rules is provided in 
Appendix~\ref{appendix:base-calculus}.

\section{Semialgebraic Invariance}

Now we begin our axiomatic analysis of invariance of semialgebraic formulas 
under the flow of ODEs in \dL. From here on, assume domain constraint $Q \equiv true$, 
since it is not central to the ideas presented and is definable \cite{DBLP:conf/lics/Platzer12b}. 
A more general version of the proof rules and axioms developed in this section are 
proved in Appendix~\ref{appendix:proofs}, for ODEs with semialgebraic 
domain constraint $Q$.
\subsubsection{Semialgebraic formulas.} Semialgebraic formulas characterize 
\emph{semialgebraic sets}, i.e., sets formed by finite unions and intersections of 
sets defined by $\{p \geq 0\}$ and $\{q > 0\}$, where $p$ and $q$ are polynomials 
over considered variables.
\begin{remark}
  This paper employs a slight abuse of notation: since logical formulas $P$ also 
  characterize sets $P \subseteq \R^{n}$, the symbols are used interchangeably 
  whenever the context is clear, and additional context is provided when necessary.
\end{remark}

Normalized semialgebraic formulas $P$ are given in the 
following disjunctive normal form (DNF), where $p_{ij}$ and $\tilde{p}_{ij}$ are polynomial 
terms:
\begin{equation}\label{eq:semialgebraic-formula}
  P \equiv \bigvee^{M}_{i = 0}\left(\bigwedge^{m(i)}_{j = 0} p_{ij} \geq 0 \wedge \bigwedge^{n(i)}_{j = 0}\tilde{p}_{ij} > 0\right)
\end{equation}
Invariance of formulas of the form (\ref{eq:semialgebraic-formula}) under the flow 
of ODEs is the central concern of this paper. We define semialgebraic invariance 
next.
\begin{definition}[Semialgebraic invariance]
  Let $P$ be a semialgebraic formula in normal form as in (\ref{eq:semialgebraic-formula}) 
  then formula $P$ is called an invariant if it was true at the beginning, and 
  it continued to stay true during and after the evolution of an ODE of the form 
  $x' = f(x)$ for an arbitrary amount of time. This is captured by the following \dL formula:
  \[P \Limplies \fBox[x' = f(x)][P]\]
\end{definition}

\subsection{Local Progress}

The logical characterization of \emph{local progress} was first introduced in 
\cite[Section~6.1]{DBLP:conf/lics/PlatzerT18} and later generalized in \cite{DBLP:journals/jacm/PlatzerT20}, 
which enabled the prior completeness results of semialgebraic invariance in \dL 
\cite{DBLP:conf/lics/PlatzerT18}. Here we briefly go over the local progress 
properties, which we will utilize to express local egress later. The 
following $\bigcirc$ modality characterizes \emph{local progress} in \dL \cite[Pg.~23]{DBLP:journals/jacm/PlatzerT20}:
\begin{equation}\label{form:local-progress}
  \fDia[\ode{x}{f(x)}[Q]][\bigcirc] \defequiv \fDia[\ode{x}{f(x)}[Q \Lor x = y]][x \neq y]
\end{equation}
The above modality is used along with an initial state assumption 
$x=y$. The local progress modality $\bigcirc$ expresses that starting from a limiting state 
$x = y$, the ODE locally evolves the variables $x$, for some non-trivial finite time, 
such that $x \neq y$ while $Q$ 
holds true. Observe that the disjunction in $\fDia[\ode{x}{f(x)}[Q]][\bigcirc]$ allows 
such a limit point $x = y$ to not be included in $Q$, which means when $Q$ represents 
an open set, ODE solutions can start on its topological boundary outside $Q$ and 
progress inside. Consequently, the implication that local progress is only restricted 
to all points in the closure of $Q$ (denoted as $\closure{Q}$) is immediate.

Local progress has exact arithmetic characterizations using Lie derivatives of the 
formula under consideration along an associated ODE. Specifically, the 
\emph{progress formula} encodes information of local progress for 
a given formula which is defined as follows \cite{DBLP:conf/lics/PlatzerT18,DBLP:journals/jacm/PlatzerT20}.
\begin{definition}[Progress formula \cite{DBLP:conf/lics/PlatzerT18}]
  The \emph{progress formula} $\dot{p}^{(*)} \sim 0$ $(\sim \ \in \{>, =\})$ of a 
  polynomial $p$ of rank $N \geq 1$ with associated ODE $x' = f(x)$ along which 
  Lie derivatives are computed is as follows:
  \begin{equation}
    \begin{aligned}
      \dot{p}^{(*)} > 0 \ \defequiv \ & p \geq 0 \Land (p = 0 \Limplies \dot{p} \geq 0) \Land (p = 0 \Land \dot{p} = 0 \Limplies \dot{p}^{(2)} \geq 0) \\
      & \Land \dots \\
      & \Land (p = 0 \Land \dot{p} = 0 \Land \dots \Land \dot{p}^{(N-2)} = 0 \Limplies \dot{p}^{(N-1)} > 0) \\
      \dot{p}^{(*)} = 0 \ \defequiv \ & p = 0 \Land \dot{p} = 0 \Land \dots \Land \dot{p}^{(N-1)} = 0
    \end{aligned}
  \end{equation}
  Progress formula $\dot{p}^{(*)} \geq 0$ is similarly definable as 
  $\dot{p}^{(*)} > 0 \Lor \dot{p}^{(*)} = 0$. The progress formula is written 
  as $\dot{p}^{-(*)}$ when the Lie derivatives are taken w.r.t $x' = -f(x)$.
\end{definition}

The formula $\dot{p}^{(*)} = 0$ is also known as the \emph{differential radical formula} \cite{DBLP:conf/lics/PlatzerT18,DBLP:journals/jacm/PlatzerT20}.
The key fact that enables the completeness of semialgebraic invariance is that the 
progress formulas $\dot{p}^{(*)} \sim 0$ are \emph{finite}. 
Recall that the ring $\R$ is Noetherian, hence the polynomial ring $\R[x]$ is also Noetherian, as a 
consequence of Hilbert's basis theorem, all the ascending chains of ideals in $\R[x]$ 
are finite \cite[Chap.~2, \S5, Theorem~7]{cox1997ideals}. Since $p$ is a polynomial, 
all the higher Lie derivatives along the polynomial ODE $x' = f(x)$ are also 
polynomials, therefore, there exists an $N \geq 1$ called 
the \emph{rank} such that the following identity is satisfied for some cofactor 
polynomials $g_{i}$ \cite{DBLP:conf/tacas/GhorbalP14,novikov1999trajectories,DBLP:conf/lics/PlatzerT18}:
\begin{equation}
  \dot{p}^{(N)} = \sum_{i=0}^{N-1} g_{i}\dot{p}^{(i)}
\end{equation}
For a given polynomial, this \emph{rank} $N$ is computable via successive ideal 
membership tests \cite{novikov1999trajectories,DBLP:conf/lics/PlatzerT18}.
The atomic progress formulas can be lifted to the general case of arbitrary semialgebraic 
formulas in normal form.
\begin{definition}[Semialgebraic progress formula \cite{DBLP:conf/lics/PlatzerT18}]
  For a semialgebraic formula $P$ in normal form as in (\ref{eq:semialgebraic-formula}) 
  its progress formula is defined as follows:
  \begin{equation}\label{eq:semialgebraic-progress-formula}
    \dot{P}^{(*)} \equiv \bigvee^{M}_{i = 0}\left(\bigwedge^{m(i)}_{j = 0} \dot{e}^{(*)}_{ij} \geq 0 \wedge \bigwedge^{n(i)}_{j = 0}\dot{\tilde{e}}^{(*)}_{ij} > 0\right)
  \end{equation}
\end{definition}

The negation operation on semialgebraic progress formulas is also of interest when 
studying local progress properties. Consequently, the following observation on 
the symmetry of negated progress formulas is of importance, and will be called upon 
later for local egress characterizations and the completeness proofs.
\begin{lemma}[Negated semialgebraic progress formula \cite{DBLP:conf/lics/PlatzerT18,DBLP:journals/jacm/PlatzerT20}]\label{lem:negated-progress}
  The local progress of negation is equivalent to the negation of local progress. Here, formulas 
  $P$ and $\Lnot P$ are semialgebraic formulas in disjunctive normal form (DNF).
  \[(\dot{\Lnot P})^{(*)} \Liff \Lnot (\dot{P}^{(*)})\]
\end{lemma}
\begin{proof}[Sketch]
  Proof of the equivalence is given in Appendix~\ref{appendix:lple}. \qed
\end{proof}

This brings us to the completeness results of local progress, which says all local 
progress properties of a given semialgebraic formula $P$ are proof-theoretically reducible to its 
finite and computable progress formula, which is a formula of $\text{FOL}_{\mathbb{R}}$ 
and is decidable \cite{bochnak2013real}. Following from Lemma~\ref{lem:negated-progress} 
local progress modality $\bigcirc$ is also self dual.
\begin{lemma}[Local progress completeness \cite{DBLP:conf/lics/PlatzerT18,DBLP:journals/jacm/PlatzerT20}]\label{lem:LP-completeness}
  The local progress axiom \lref{ax:LP} and the dual axiom \lref{ax:LP_dual_complete} 
  derives from \lref{ax:Cont}, \lref{ax:Uniq}. 
  Variables $y$ are fresh in the ODE $x' = f(x)$ and semialgebraic formula $P$ in axiom \lref{ax:LP}.
  \begin{align*}
    \axtag{ax:LP} \quad & \lquote{ax:LP} \\
    \axtag{ax:LP_dual_complete} \quad & \lquote{ax:LP_dual_complete}
  \end{align*}
\end{lemma}

Lemma~\ref{lem:LP-completeness} will come in handy in various places in the rest of 
this paper, including relating local progress to local egress and eventually proving 
the latter's completeness.

\subsection{Local Egress}

Here we develop the logical characterization of \emph{local egress}, which provides an alternate 
viewpoint for proving semialgebraic invariance, and is also the crux of our axiomatization.

\begin{definition}[Exit set \cite{conley1978isolated,DBLP:journals/jsc/GhorbalS22}]
  The \emph{exit set} of a set $S \subseteq \mathbb{R}^{n}$ along the (local) flow 
  of an ODE $x' = f(x)$ is defined as
  \[\exit{f}{S} = \{x \in S \mid \varphi(0) = x, \forall \zeta > 0 \exists t \in (0,\zeta). \hspace{0.3em} \varphi(t) \notin S\}.\]
\end{definition}
First introduced by Conley \cite{conley1978isolated}, exit sets define 
the set of states in $S$ from where solutions immediately leave the set $S$. An immediate 
observation one can make is that such points can only lie on the boundary of $S$ 
(denoted as $bdr(S)$).\footnote{The notation $\partial S$ is more common for 
denoting the boundary of $S$. In this paper, however, we reserve the $\partial$ 
symbol for partial derivatives, and use $bdr(S)$ instead, to not cause any confusion.}

\begin{lemma}\label{lem:exit-boundary}
  For a set $S \subseteq \R^{n}$ and an ODE $x' = f(x)$, $\exit{f}{S} \subseteq bdr(S)$.
\end{lemma}
\begin{proof}
  Let $x \in \exit{f}{S}$ and also assume that $x \in \interior{S}$, where 
  $\interior{S}$ is the topological interior of set $S$. There exists an $\epsilon > 0$ 
  such that the open ball centered at $x$ with radius $\epsilon$, 
  $B(x, \epsilon) \subset \interior{S}$, is true. By continuity of the solution 
  $\phi(\cdot,x)$ w.r.t time, there exists a $\delta > 0$ such that for all $t \in [0,\delta)$, 
  $\|\phi(t,x) - x \| < \epsilon$, which means $\phi(t,x) \in B(x,\epsilon) \subset \interior{S}$. 
  This causes a contradiction, as $x \in \exit{f}{S}$, which requires for all 
  $\zeta > 0$ there is some $t \in (0,\zeta)$ such that $\phi(t,x) \notin S$, 
  and we know $\zeta \neq \delta$, this 
  must mean $x \notin \interior{S}$. Since we know by definition $\exit{f}{S} \subseteq S$, 
  which implies $\exit{f}{S} \subseteq bdr(S)$. \qed
\end{proof}

Based on the idea of exit sets, we can logically define the property \emph{local egress} 
of a formula $P$, which characterizes all the states from where the solution of 
an ODE cannot \emph{locally progress} without violating $P$. 
The following formula logically characterizes local egress using the 
local progress modality:
\begin{equation}\label{form:local-egress}
  x = y \Limplies (P \Land \fDia[\ode{x}{f(x)}[\Lnot P]][\bigcirc])
\end{equation}
Local egress properties can be deciphered by looking at the structure of formula~(\ref{form:local-egress}) 
itself. The left conjunct of 
(\ref{form:local-egress}) says, the current state must satisfy the formula $P$, 
which means the current limiting state $x=y$ must be in the set defined by the formula $P$. 
The right conjunct $\fDia[\ode{x}{f(x)}[\Lnot P]][\bigcirc]$ on the other hand 
says, from the current limiting state $x=y$ the ODE flow must locally progress in $\Lnot P$. Recall 
from (\ref{form:local-progress}) that there is a disjunction in the local progress modality $\bigcirc$, which allows 
the limiting state $x=y$ to not be included in $\Lnot P$. Now combining both the 
conjuncts of (\ref{form:local-egress}), we can see \emph{local egress} property 
encompasses all the states starting in $P$ which immediately depart out of $P$ 
to \emph{locally progress} in $\Lnot P$.

\begin{wrapfigure}{r}{0.35\textwidth}
  \centering
  \vspace{-25pt}
  \includegraphics[width=0.33\textwidth]{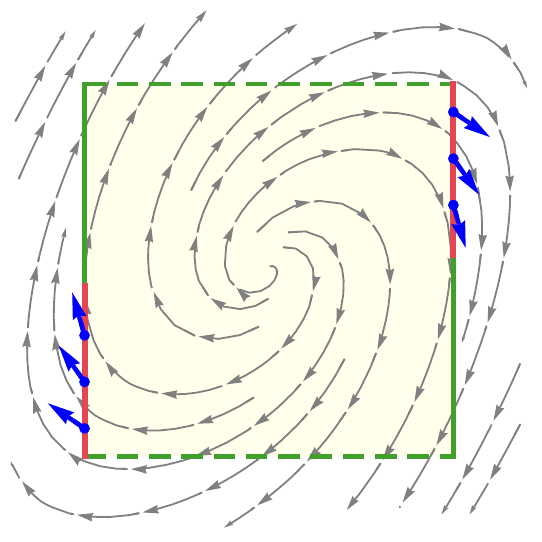}
  \vspace{-10pt}
  \caption{Solutions of $\alpha_{e}$ (in \blue{blue}) starting on the segments of the closed boundary of $R$ (in \textcolor{CatMaroonLatte}{red}) immediately 
  depart $R$.}
  \label{fig:example-2}
  \vspace{-20pt}
\end{wrapfigure}

A visual understanding of local egress can be built by appealing to our running 
example $\alpha_{e}$ with the half-open region $R$ from Example~\ref{example}. Bringing our attention to Figure~\ref{fig:example-2}, 
we can see all the solutions of $\alpha_{e}$, which start on the \textcolor{CatMaroonLatte}{red} 
segments on the boundary of $R$, immediately depart $R$ and locally progress in $\Lnot R$. 
This can be seen from the solution vectors (\blue{blue} arrows) for the points 
on the boundary pointing outwards. 

One can already observe, that nonexistence 
of such points on the boundary implies the set must be invariant, at least for closed 
sets. The case for open sets is the interesting one, given that open sets do not 
include their topological boundaries, which means limit points like $x=y$ cannot be 
part of open sets and solutions can always locally evolve while staying inside open sets. But, 
as one can see in Figure~\ref{fig:example-2}, globally the solutions do leave the 
region $R$ from its open boundary (dashed \textcolor{CatGreenLatte}{green}). Handling 
cases like these will be looked at in the  later sections. 

\begin{lemma}[Local egress progress]\label{lem:LEP}
  Axiom \lref{ax:LEP} formally relates local egress and local progress properties. 
  The axiom is syntactically derivable in \textup{\dL}'s proof calculus.
  \[\axtag{ax:LEP} \quad \Lnot (\underbrace{P \Land \fDia[\ode{x}{f(x)}[\Lnot P]][\bigcirc]}_{\textup{local egress}}) \Liff (P \Limplies \underbrace{\fDia[\ode{x}{f(x)}[P]][\bigcirc]}_{\textup{local progress}})\]
\end{lemma}
\begin{proof}[Sketch]
  The axiom is derived syntactically in both directions of the equivalence using 
  axioms \lref{ax:LP_dual_complete} and \lref{ax:LP_dual_forward} in \dL. 
  The full proof can be found in Appendix~\ref{appendix:lple}.
  \qed
\end{proof}

Lemma~\ref{lem:LEP} expresses the relation between local egress and local progress properties. 
We can see that the two properties aren't exactly symmetric, which means they are 
not simply the negation of each other. This is because of the inner implication in 
the RHS of the equivalence, which semantically is equivalent to the set inclusion 
$\sem{P} \subseteq \sem{\fDia[\ode{x}{f(x)}[P]][\bigcirc]}$.

\subsubsection{Local egress completeness.}
Similar to how progress formulas completely characterize local progress properties, 
we will see how local egress properties, also can be characterized by computable 
egress formulas.
\begin{definition}[Egress formula]\label{def:egress-formula}
  The following \emph{finite} formula characterizes local egress for a 
  semialgebraic formula $P$ and an associated ODE $x' = f(x)$.
  \[x = y \Limplies (P \Land (\dot{\Lnot P})^{(*)})\]
\end{definition}

It is not surprising to see in Definition~\ref{def:egress-formula} 
that the egress formula of $P$ is built from the progress formula of $\Lnot P$, as the 
relation between local egress and progress has already been established in Lemma~\ref{lem:LEP}. 
Moreover, we know the completeness of local progress and its associated progress 
formulas from Lemma~\ref{lem:LP-completeness}, and that they are finitely computed, 
making egress formulas also \emph{finite}. 
Now, the remaining question is on the completeness of local egress itself, answer to which 
is provided by the following lemma.
\begin{lemma}[Local egress completeness]\label{lem:LE-completeness}
  The complete local egress axiom \lref{ax:LE} derives syntactically in \dL. 
  Variables y are fresh in the ODE $x' = f(x)$ and the semialgebraic 
  formula $P$.
  \[\axtag{ax:LE} \quad \lquote{ax:LE}\]
  Similar equivalence also holds for backward flow, i.e., 
$x=y \Limplies (\Lnot(P \Land (\dot{\Lnot P})^{-(*)}) \Liff \Lnot (P \Land \fDia[\ode{x}{-f(x)}[\Lnot P]][\bigcirc]))$.
\end{lemma}
\begin{proof}[Sketch]
  Completeness is proven using axioms \lref{ax:LEP} and \lref{ax:LP}. The full proof 
  can be found in the Appendix~\ref{appendix:lple}.
  \qed
\end{proof}
This shows that \emph{all} local egress properties can be equivalently be represented 
in first-order real arithmetic by the finitely computed egress formulas, hence are 
decidable \cite{bochnak2013real}. Next we will see how local egress properties can 
be utilized to prove completeness of semialgebraic invariance.

\subsection{Semialgebraic Invariance Completeness}

Now we move on to proving completeness of semialgebraic invariance in \dL. The completeness 
proofs primarily utilize the proof technique of \emph{real induction} \cite{clark2019instructor}, 
which is internalized in \dL for ODE solutions by the axiom \lref{ax:RI}.
\begin{lemma}[Real induction \cite{DBLP:journals/jacm/PlatzerT20,clark2019instructor}]\label{lem:RI}
  The real induction axiom is sound and internalizes the real induction principle, 
  variables $y$ are fresh in $[x' = f(x)]P$.
  \begin{align*}
    \axtag{ax:RI} \quad & \fBox[x' = f(x)][P] \ \Liff \\
    & \forall y \fBox[\ode{x}{f(x)}[P \Lor x = y]][(x=y \Limplies P \Land \fDia[\ode{x}{f(x)}[P \Lor x = y]][x \neq y])] 
  \end{align*}
\end{lemma}
A general version of the real induction axiom \lref{ax:RI&} which incorporates arbitrary 
domain constraints is given in Appendix~\ref{appendix:extended-axioms} Lemma~\ref{lem:RI&}.

\begin{theorem}[Complete semialgebraic anti-departure]\label{thm:SAD}
  The syntactically derived semialgebraic anti-departure axiom \lref{ax:SAD} is \emph{complete} for proving \emph{all} 
  semialgebraic invariance properties of ODEs in \emph{\dL}. Here, $P$ is a semialgebraic formula.
  \[\axtag{ax:SAD} \quad \forall x(P \Limplies \fBox[x' = f(x)][P]) \Liff \forall x\Lnot (P \Land (\dot{\Lnot P})^{(*)}) \Land \forall x\Lnot (\Lnot P \Land \dot{P}^{-(*)})\]
\end{theorem}
\begin{proof}[Sketch]
  Both directions of the equivalence in the semialgebraic anti-departure axiom \lref{ax:SAD} 
  derive syntactically in the \dL proof calculus. The proof primarily utilizes axioms 
  \lref{ax:RI}, \lref{ax:Init}, \lref{ax:Cont}, \lref{ax:LE}, and \lref{ax:LP}, along 
  with other base \dL axioms.
  A more general version of the axiom \lref{ax:SAD&} with semialgebraic domain constraint $Q$ is 
  derived in Appendix~\ref{appendix:sad} Theorem~\ref{thm:SAD&}. Consequently, axiom \lref{ax:SAD} in 
  Theorem~\ref{thm:SAD} follows directly when $Q \equiv true$. \qed
\end{proof}

This makes \dL's proof calculus \emph{complete} for deciding semialgebraic invariance. 
The syntactic nature of the proof enables, not just the construction of invariance 
proofs, but also \emph{disproofs}, when a given semialgebraic formula is \emph{not} 
an invariant. An immediate corollary to Theorem~\ref{thm:SAD} is the following proof 
rule.

\begin{corollary}[Semialgebraic anti-departure]\label{cor:sAD}
  Given a semialgebraic formula $P$ its invariance under the flow of a system of 
  ODEs $x' = f(x)$ is provable in \emph{\dL} using proof rule \lref{pr:sAD}.
  \begin{prooftree}
    \AxiomC{$\vdash \Lnot (P \Land (\dot{\Lnot P})^{(*)})$}
    \AxiomC{$\vdash \Lnot (\Lnot P \Land (\dot{P})^{-(*)})$}
    \LeftLabel{\axtag{pr:sAD} \quad}
    \BinaryInfC{$P \vdash [x' = f(x)]P$}
  \end{prooftree}
\end{corollary}
\begin{proof}[Sketch]
  The complete semialgebraic anti-departure proof rule \lref{pr:sAD} derives syntactically 
  from axiom \lref{ax:SAD}.
  A general version of the proof rule \lref{pr:sAD&} is derived in Appendix~\ref{appendix:sad} Corollary~\ref{cor:sAD&}, 
  which handles semialgebraic domain constraints $Q$. As a consequence, 
  proof rule \lref{pr:sAD} is derived when $Q \equiv true$. \qed
\end{proof}

Above proof rule reduces \emph{all} questions of semialgebraic invariance to questions 
involving local egress that are equivalent to first-order real arithmetic egress 
formulas, which is decidable by quantifier 
elimination \cite{bochnak2013real}. The proof rule \lref{pr:sAD} was first proved 
complete semantically for \emph{polynomial ODEs} and \emph{semialgebraic sets}, 
primarily utilizing the continuity properties of solutions of polynomial ODEs 
\cite[Theorem~23]{DBLP:journals/jsc/GhorbalS22}. However, the resulting decision 
procedure termed \emph{exit set emptiness} (\textsf{ESE}) is \emph{algorithmic} 
\cite[Theorem~34]{DBLP:journals/jsc/GhorbalS22}, whereas axiom \lref{ax:SAD} and 
proof rule \lref{pr:sAD} derive \emph{syntactically} in \dL's proof calculus.

As a consequence of Corollary~\ref{cor:sAD}, we can syntactically derive the 
existing complete \dL proof rule \lref{pr:sAI} using \lref{pr:sAD}. Proof rule 
\lref{pr:sAI} was introduced and shown to be complete for all semialgebraic 
invariants utilizing the local progress characterization in \cite{DBLP:conf/lics/PlatzerT18,DBLP:journals/jacm/PlatzerT20}.

\begin{corollary}[Semialgebraic invariants \cite{DBLP:conf/lics/PlatzerT18,DBLP:journals/jacm/PlatzerT20}]\label{cor:sAI}
  The semialgebraic invariants proof rule \lref{pr:sAI} is derivable from 
  \lref{pr:sAD}.
  \begin{prooftree}
    \AxiomC{$P \vdash \dot{P}^{(*)}$}
    \AxiomC{$\Lnot P \vdash  (\dot{\Lnot P})^{-(*)}$}
    \LeftLabel{\axtag{pr:sAI} \quad}
    \BinaryInfC{$P \vdash \fBox[\ode{x}{f(x)}][P]$}
  \end{prooftree}
\end{corollary}
\begin{proof}[Sketch]
  The proof rule \lref{pr:sAI} is derived using \lref{pr:sAD} and other propositional 
  proof rules. The general version of the proof rule \lref{pr:sAI&} which handles 
  semialgebraic domain constraints is proved in Appendix~\ref{appendix:sad} Corollary~\ref{cor:sAI&}. \qed
\end{proof}

\begin{remark}
  Unlike \lref{pr:sAD}, existing \dL proof rule \lref{pr:sAI} does not enjoy the 
  syntactic decidability benefits, even though similar topological observations were 
  acknowledged by the authors in \cite{DBLP:journals/jacm/PlatzerT20}. This is primarily 
  because \lref{pr:sAI} is based on local progress, which studies flows of 
  ODEs ``inside''\footnote{Generally, the notion of \emph{inside} and \emph{outside} 
  only makes sense for sets and not logical formulas, since logical formulas are 
  either \emph{true} or \emph{false}. However, the semialgebraic logical formulas in this paper also 
  happen to characterize semialgebraic sets, wherein the idea of inside and outside 
  helps in building intuition, hence the quotation marks.}
  of a semialgebraic formula (characterizing flows inside a semialgebraic set), whereas 
  local egress studies flows of ODEs departing ``out'' of a semialgebraic formula 
  (characterizing flows departing out of a semialgebraic set). This subtle difference is made 
  clear in the next section.
\end{remark}

\begin{remark}
  At this point, the keen readers might be wondering why the egress formula 
  under the \emph{reverse} flow of the ODE $(\Lnot P \Land \dot{P}^{-(*)})$ is necessary for 
  deciding invariance of the semialgebraic formula $P$. The reason behind this is 
  topological, specifically it has to do with deciding whether the ODE solution 
  can depart out of a topologically open set (atomically open formula), and it is 
  precisely this property that makes axiom \lref{ax:SAD} and proof rule \lref{pr:sAD} 
  complete for deciding semialgebraic invariance. The intuition behind the reverse 
  flow characterization is built in the following section.
\end{remark}

\section{Topological Properties}

So far we have seen the complete axiomatization of semialgebraic invariance 
using the local egress characterizations. However, we haven't really utilized the 
topological properties of local egress, in fact, these properties are precisely 
the point of interest, which motivated this new axiomatization endeavor. In this 
section we will show, how the underlying topological properties of atomically open 
formulas enable syntactically deciding their local egress properties, resulting 
in efficient ODE invariance proofs.

\subsection{Open and Closed Sets}

Before we can jump into deciding local egress properties of atomically open formulas 
syntactically, we need to take a little detour, to recognize how topologically open sets 
(atomically open formulas) are fundamentally different from topologically closed 
sets (atomically closed formulas).

Recall that $\closure{S} = S \cup bdr(S)$, where $\closure{S}$ is the topological closure of 
set $S$, and $bdr(S)$ is the boundary of $S$. When $S$ is a closed set, it includes 
its boundary, and hence $S = \closure{S}$. When $S$ is an open set, it does not include 
its boundary, so $S \subset \closure{S}$ or equivalently $S = \closure{S} \; \backslash \; bdr(S)$. 
In order to understand the subtlety involved when deciding invariance of open and closed 
sets, and how the backward flow shows up in \lref{ax:SAD} and \lref{pr:sAD}, we 
go back to our running example $\alpha_{e}$ and the half-open region $R$ from 
Example~\ref{example}. From here on assume an initial state assumption of a limit 
point $x=y$ to be true.

\begin{wrapfigure}{r}{0.35\textwidth}
  \centering
  \vspace{-39pt}
  \subcaptionbox{}{
  \includegraphics[width=0.33\textwidth]{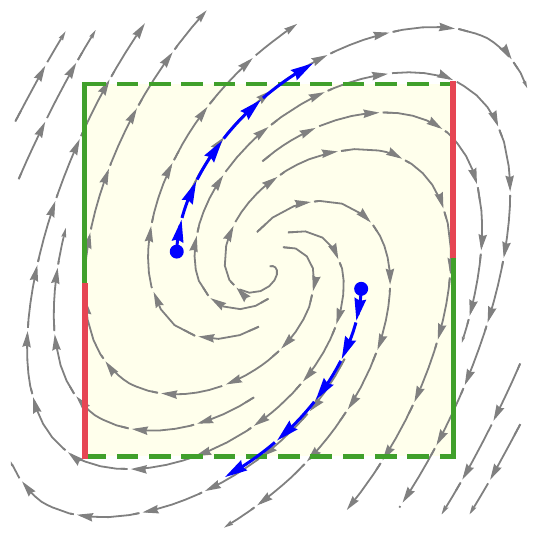}
  }

  \subcaptionbox{}{
  \includegraphics[width=0.33\textwidth]{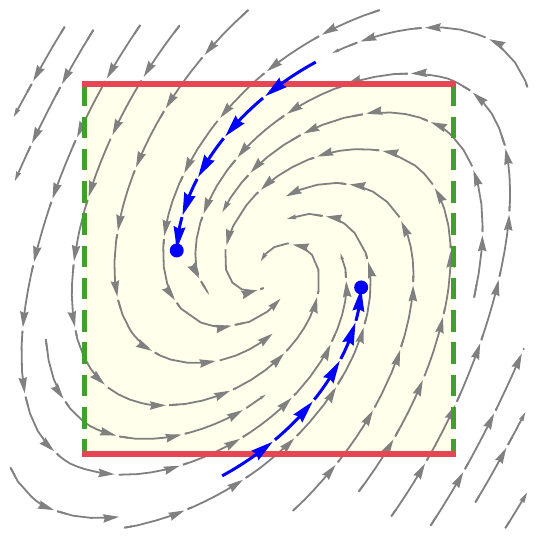}
  }
  \vspace{-8pt}
  \caption{Under the forward flow of $\alpha_{e}$ in (a) the two solutions depart 
    $R$ from the open boundary (dashed \textcolor{CatGreenLatte}{green}). On the other 
    hand, under the backward flow of $\alpha_{e}$ in (b) the two solutions enter back in 
    $R$ through closed boundary of $\Lnot R$, alternatively they depart $\Lnot R$.}
  \label{fig:example-3}
  \vspace{-40pt}
\end{wrapfigure}

\vspace{-10pt}
\subsubsection{Egress out of sets.}
Starting from a point $x=y$, recall from Lemma~\ref{lem:exit-boundary} that the flow 
can only locally egress out of a set $S$ if it starts on the boundary, meaning 
$y \in bdr(S) \Limplies y \in S \Land y \in \closure{S}$, which is only true when 
$S$ is a topologically closed set. Otherwise, if $S$ is topologically open, then 
$y \in bdr(S) \Limplies y \notin S \Land y \in \closure{S}$, which means if the solution 
started at such a limit point $x=y$, the solution has already departed the set $S$. 
Hence, solutions can only locally egress out of closed sets. This gives us a hint 
at how local egress properties of open sets (atomically open formulas) can be decided 
syntactically, as they are always false.

However, this would mean 
the solutions leaving $R$ from its open boundary under the forward flow of $\alpha_{e}$ 
in Figure~\ref{fig:example-3} (a) are not captured by local egress properties. Cases 
like these can be understood by looking at them under the backward flow.

\vspace{-10pt}
\subsubsection{Progress into sets.}
Another way to look at this problem is through the lens of local progress under the 
backward flow of the ODE. Again consider starting from a point $x=y$, but this time 
solutions \emph{progress} into $S$ under the backward flow if $y \in bdr(S) \Limplies y \in S \Land y \in \closure{S}$, 
when $S$ is closed, and $y \in bdr(S) \Limplies y \notin S \Land y \in \closure{S}$, when 
$S$ is open. But in either cases solutions can locally progress into $S$, because 
recall that $\fDia[\ode{x}{-f(x)}[S]][\bigcirc]$ from (\ref{form:local-progress}) 
allows such limit points to not be included in $S$ because of the disjunction.

Going back to our example, from Figure~\ref{fig:example-3} (b) we can see under the 
backward flow the two solutions locally progress into $R$ starting from the closed 
boundary of $\Lnot R$, which means in the forward flow the solutions must have 
departed $R$ through its open boundary. Another way to look at this is, the two 
solutions locally egress out of $\Lnot R$ through its closed boundary. Hence, local 
egress property still captures the flow departing from the open boundary but from 
the perspective of $\Lnot R$ instead, as $\Lnot R$ has a closed boundary whenever 
$R$ has an open boundary. This insight enables the syntactic reasoning of open sets 
while still capturing the solution's behavior at the same time.

This is exactly why the forward and backward flow are both necessary for deciding 
semialgebraic invariance, and this is exactly the reason that makes proof rule \lref{pr:sAD} 
and axiom \lref{ax:SAD} complete for proving semialgebraic invariance.

\subsection{Real Arithmetic Reasoning}

Based on the topological properties of open sets, we can derive axioms that will 
allow us to decide syntactically, whether the ODE solution can locally egress out 
of atomically open formulas (characterizing topologically open sets). This enables 
deciding specifically those egress formulas, which are formulas of first-order real arithmetic, 
corresponding to local egress properties of topologically open sets without 
quantifier elimination.

\begin{proposition}[Open egress formula]\label{prop:EFO}
  Local egress of atomically open formulas $(p > 0)$ characterizing topologically 
  open sets is equivalent to \emph{false}.
  \[\axtag{ax:EFO} \quad \lquote{ax:EFO}\]
\end{proposition}
\begin{proof}[Sketch]
  The proof utilizes axioms \lref{ax:LP}, \lref{ax:Cont}, \lref{ax:Init}, and other 
  propositional rules. The syntactic sequent proof follows similar ideas from the 
  semantic proof of Lemma~\ref{lem:exit-boundary}, primarily utilizing the continuity 
  property of the ODE solution, which is internalized in \dL by the \lref{ax:Cont} axiom. 
  The full proof can be found in Appendix~\ref{appendix:topo-properties}. \qed
\end{proof}

Observe that the egress formula on the LHS of the equivalence in Proposition~\ref{prop:EFO} 
is a first-order formula of real arithmetic, which we have axiomatically proved 
to be always equivalent to \emph{false}. Hence, not requiring any real arithmetic decision 
procedures, like quantifier elimination, whose current implementations are known 
to be doubly-exponential in worst-case time complexity \cite{bochnak2013real}.

The following examples showcase the effectiveness of the presented proof 
rule \lref{pr:sAD} for efficient ODE invariance proofs. The examples also illustrate 
the syntactic decidability using the axiom \lref{ax:EFO}.
\begin{example}[\cite{arrowsmith1990introduction}]\label{example-proof-1}
  Prove whether a set defined by the formula $F \defequiv x - y^{2} > 0$ 
  is an invariant for the following system of ODEs
  \begin{align*}
    \alpha \defequiv x' = x - y^{2}, \ y' = y(x - y^{2})
  \end{align*}
  \begin{proof}
    After some propositional rewriting we begin the proof by a direct application 
    of \lref{pr:sAD} as follows,
    \begin{sequentproof}
      \ax*[ax:EFO]{}{\Lnot(F \Land (\dot{\Lnot F})^{(*)})}
      \ax{}{\Lnot(\Lnot F \Land \dot{F}^{-(*)})}
      \bi[pr:sAD]{F}{\fBox[\ode{x}{x-y^{2}}, \ode{y}{y(x-y^{2})}][F]}
    \end{sequentproof}
    Next we can directly apply axiom \lref{ax:EFO} as we already know $F$ is an 
    atomically open formula, hence its \emph{egress formula} is equivalent to $false$, 
    taking the negation of which closes the branch.
  
    Continuing with the right premise, we know $\Lnot F \equiv y^{2} - x \geq 0$ 
    is now atomically closed, so we can no longer appeal to the powers of 
    \lref{ax:EFO}. Now we have to compute the syntactic Lie derivatives of $x-y^{2}$ 
    w.r.t the reverse flow, i.e., $\ode{x}{y^{2} - x}, \ \ode{y}{y(y^{2}-x)}$ for 
    $\dot{F}^{-(*)}$, which is done in the following fashion.
    \begin{align*}
      \begin{aligned}
        1^{\text{st}} \text{ Lie derivative} &\equiv \Lie{-\alpha}{x - y^{2}} \hspace{-1em} & &= y^{2} - x - 2y^{2} (y^{2} - x) \\
        & & &= (x - y^2)(-1 + 2 y^2)
      \end{aligned}
    \end{align*}
    Here the rank of the polynomial is $N = 1$, as the ascending chain of ideals 
    stabilizes at $N = 1$, which means, $I_{0} = I_{1} = I_{2} = \cdots$, where 
    $I_{0}$ is the ideal generated by the $0^{\text{th}}$ Lie derivative and so on (recall 
    the $0^{\text{th}} \text{ Lie derivative} \equiv x - y^{2}$). 
    This is done by checking the membership of the Lie derivative in the current ideal, 
    one of the ways this can be achieved is by computing the Gr\"{o}bner basis of 
    the current ideal and reducing the next Lie derivative using this basis \cite{cox1997ideals}, if the 
    remainder after reduction is zero then the Lie derivative is already in the 
    ideal and further Lie derivative computations aren't required, but, if the remainder 
    after reduction is not zero, then the computed Lie derivative is added to the 
    ideal and the process continues until the ideal chain stabilizes. With that out of the 
    way, we can write down the \emph{egress formula} of $\Lnot F$ as follows,
    \begin{align*}
      \Lnot F \Land \dot{F}^{-(*)} \equiv \ &(y^{2} - x \geq 0) \Land (x - y^{2} \geq 0) \\ 
      & \Land (x - y^{2} = 0 \Limplies -x + y^{2} + 2xy^{2} - 2y^{4} > 0)
    \end{align*}
  
    Now we can discharge this to an external decision procedure for quantifier elimination, 
    which results in $false$ and taking its negation finishes the proof.
    \begin{sequentproof}[align]
      \ax*[ax:EFO]{}{\Lnot(F \Land (\dot{\Lnot F})^{(*)})}
      \ax*[Real]{}{\Lnot(\Lnot F \Land \dot{F}^{-(*)})}
      \bi[pr:sAD]{F}{\fBox[\ode{x}{x-y^{2}}, \ode{y}{y(x-y^{2})}][F]}
    \end{sequentproof}
    \qed
  \end{proof}
\end{example}

As we saw, we deductively proved that $F$ is indeed an invariant. 
Moreover, we also showcased how part of the arithmetic was syntactically decided, 
without calling upon any (external) decision procedures, effectively making 
the proof more efficient. Unlike Example~\ref{example-proof-1}, which proved the formula 
to be an invariant, the following example showcases the completeness of the theory, 
that is, how a disproof can be constructed for a formula, which is \emph{not} an 
invariant.

\begin{example}\label{example-proof-2}
  Prove that the formula $R \defequiv x^{2} + x > 0$ is \emph{not} an invariant 
  for the simple one-dimensional ODE $x' = 1$.
  \begin{proof}
    We start with a straightforward application of the proof rule \lref{pr:sAD}.
    \begin{sequentproof}
      \ax*[ax:EFO]{}{\Lnot(R \Land (\dot{\Lnot R})^{(*)})}
      \ax{}{\Lnot(\Lnot R \Land \dot{R}^{-(*)})}
      \bi[pr:sAD]{R}{[x' = 1]R}
    \end{sequentproof}

    Next, we can directly apply axiom \lref{ax:EFO} to the formula inside the negation in left premise. Since $F$ is 
    an atomically open formula, whose local egress property can be syntactically 
    decided as $false$, taking its negation closes the branch. This particularly 
    highlights the efficiency gains, because notice that we didn't have to compute the 
    syntactic Lie derivatives for $(\dot{\Lnot R})^{(*)}$, moreover, we also didn't 
    have to call upon any external decision procedure to decide the real arithmetic.

    We are not done with the (dis)proof yet, continuing with the right premise we have 
    $\Lnot(\Lnot R \Land \dot{R}^{-(*)})$, now $\Lnot R$ is an atomically closed 
    formula, so we can no longer apply axiom \lref{ax:EFO}. Since, this is a first-order 
    real arithmetic formula it is decidable \cite{bochnak2013real}. We first write down 
    the left conjunct, which is straightforward $\Lnot R \equiv x^{2} + x \leq 0$. 

    Next, we compute the syntactic Lie derivatives of $(x^{2} + x)$ for $\dot{R}^{-(*)}$, 
    \begin{align*}
     1^{\text{st}} \text{ Lie derivative} &\equiv \Lie{(-1)}{x^{2} + x} = -2x - 1, \\ 
     2^{\text{nd}} \text{ Lie derivative} &\equiv \Lie{(-1)}{-2x - 1} = 2
    \end{align*}
    Here the \emph{rank} of $R$ is $N = 3$, since, all the higher Lie derivatives beyond $N - 1$ 
    are $0$, so we only compute till $\dot{R}^{-(N-1)}$. Also notice that the Lie 
    derivatives are computed w.r.t the backward flow ($x'=-1$). Now we can write down the 
    egress formula (formula inside the negation of right premise),
    \begin{align*}
      \Lnot R \Land \dot{R}^{-(*)} \equiv \ & (x^{2} + x \leq 0) \Land (x^{2} + x \geq 0) \\ 
      & \Land (x^{2} + x = 0 \Limplies -2x - 1 \geq 0) \\
      & \Land (x^{2} + x = 0 \Land -2x - 1 = 0 \Limplies 2 > 0)
    \end{align*}
    At this stage, all the syntactic derivations are done. Now, this resulting 
    formula can be sent to an external decision procedure for quantifier elimination, 
    which evaluates to \emph{true}, taking its negation we get \emph{false}.
    \begin{sequentproof}
      \ax*[ax:EFO]{}{\Lnot(R \Land (\dot{\Lnot R})^{(*)})}
      \ax{}{false}
      \un[Real]{}{\Lnot(\Lnot R \Land \dot{R}^{-(*)})}
      \bi[pr:sAD]{R}{[x' = 1]R}
    \end{sequentproof} \qed
  \end{proof}
  From the above (dis)proof it can be seen that the formula $R$ is indeed \emph{not} an invariant. 
  This showcases the completeness result of the theory. Also observe that 
  axiom \lref{ax:EFO} was still applicable, making the proof procedure more efficient.
\end{example}

Observe that in Example~\ref{example-proof-1} and Example~\ref{example-proof-2}, 
one of the two resulting premises from the application of proof rule \lref{pr:sAD} 
closes immediately by a straightforward application of axiom \lref{ax:EFO}. The 
remainder branch requires deciding the resulting real arithmetic 
by an external decision procedure implementing real quantifier elimination (QE). 
In the case of these particular examples, at most one QE call is made per example, 
in contrast, if proof rule \lref{pr:sAI} were to be used on the same examples, there 
would be again two resulting premises, but this time two QE calls need to be made 
per example as axiom \lref{ax:EFO} is not applicable. Similarly, when working with 
closed atomic formulas, one of the resulting premises from \lref{pr:sAD} always closes 
by \lref{ax:EFO}, as at least one of the premises involves an open egress formula, 
hence the proof requiring at most one QE call.

In the case of complex semialgebraic formulas, they are first decomposed using 
De Morgan's laws and logical equivalences (see Lemma~\ref{lem:conjunction} and Lemma~\ref{lem:disjunction} in Appendix~\ref{appendix:topo-properties}), then axiom \lref{ax:EFO} is applied 
in a divide and conquer fashion, simplifying the resulting arithmetic.
We leave out such proofs in this exposition due to space constraints, and moreover, 
the simplicity of Example~\ref{example-proof-1} and Example~\ref{example-proof-2} 
enables us to show the underlying ideas more easily.
\vspace{-5pt}
\section{Experiments}\label{sec:experiments}
\vspace{-5pt}
This section presents a set of experiments comparing the performance of proof 
rules \lref{pr:sAD} and \lref{pr:sAI} for proving semialgebraic invariance in the 
theorem prover \keymaera \cite{DBLP:conf/cade/FultonMQVP15}.

\begin{wrapfigure}{r}{0.35\textwidth}
  \centering
  \vspace{-25pt}
  \includegraphics[width=0.33\textwidth]{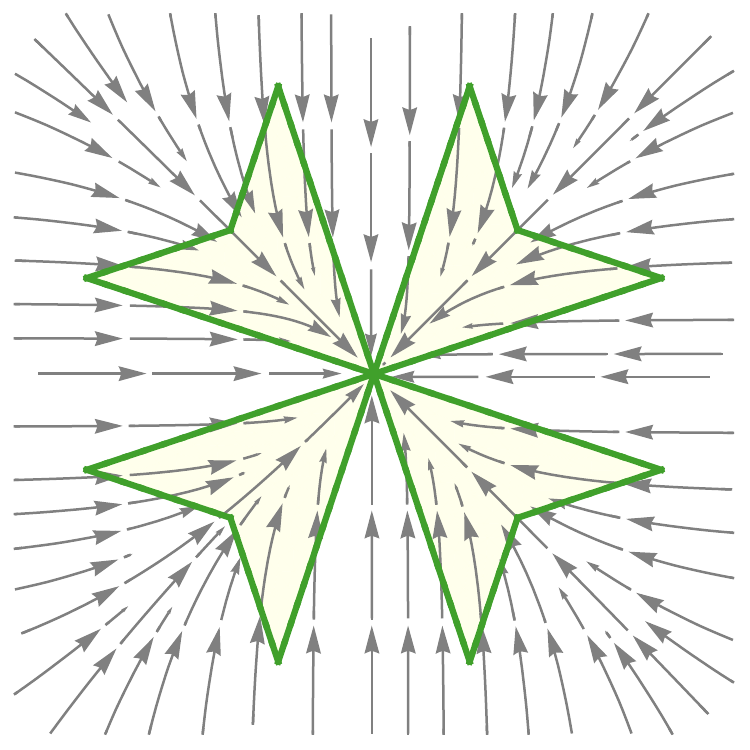}
  \vspace{-10pt}
  \caption{Invariant region for the vector field $x' = -x^{3}$, $y' = -y^{3}$ with a nontrivial boolean structure \cite[Example~42a]{DBLP:journals/jsc/GhorbalS22}.}
  \label{fig:maltese-cross}
  \vspace{-25pt}
\end{wrapfigure}

Since all the presented axioms and proof rules are derived \emph{syntactically} 
in \dL, they are implemented as \emph{tactics} in \keymaera, which are not soundness-critical. 
The soundness (and completeness) of the implementation is then ensured by the 
sound prover kernel based on the uniform substitution calculus \cite{DBLP:journals/jar/Platzer17}, 
safeguarding against derivation mistakes or implementation errors \cite{DBLP:conf/cade/FultonMQVP15}. 
In particular, the implementation of proof rule \lref{pr:sAD} involved $\sim 600$ 
lines of code, utilizing mostly the existing ODE invariance infrastructure implemented 
in \keymaera \cite{DBLP:conf/cade/FultonMQVP15,DBLP:journals/jacm/PlatzerT20}, 
and more importantly, did not involve making changes to the soundness-critical kernel.

Table~\ref{tab:runtime_comparison} shows the time it took to complete the set of 
proofs using \lref{pr:sAI} and \lref{pr:sAD}, respectively. All the proofs 
were performed using \keymaera with Mathematica~14.1 as the QE backend, running 
on an Apple M3 MacBook Air with 16 GB of memory. It is quite obvious to see that 
\lref{pr:sAD} performs better than \lref{pr:sAI} on most problems, and matching 
performance on the rest.
\vspace{-10pt}
\paragraph{Simple Systems.} For simpler systems with low degree and atomic invariants 
like Example~\ref{example-proof-1} and Example~\ref{example-proof-2}, both \lref{pr:sAI} 
and \lref{pr:sAD} perform similarly with a negligible difference in proof time. Although, 
\lref{pr:sAD} edges slightly because of the syntactic decidability advantage, as 
we saw from their respective proofs. But for some other simpler problems like 
Example~\ref{example} and Example~\ref{example:open} from Appendix~\ref{appendix:add-examples}, 
\lref{pr:sAD} does indeed perform better than \lref{pr:sAI}, with a noticeable 
spededup.
\vspace{-5pt}
\paragraph{Complex Systems.} For systems with higher degree polynomials and nontrivial 
boolean structure in the invariants, proof rule \lref{pr:sAD} provides a significant 
speedup over \lref{pr:sAI}. Especially in the case of \cite[Example~41, 42a, 42b]{DBLP:journals/jsc/GhorbalS22} 
\lref{pr:sAI} times out on all the three problems, primarily due the dense structure of the QE problems 
it produces. In contrast, \lref{pr:sAD} is able to produce a proof for all three 
problems, because of the divide and conquer approach paired with syntactic reasoning 
using \lref{ax:EFO}, which results in more QE calls, but each call involves 
resolving (relatively) simpler formulas. This can be seen for \cite[Example~42a]{DBLP:journals/jsc/GhorbalS22} 
in Figure~\ref{fig:maltese-cross}, where the invariant is defined by multiple linear 
segments with nontrivial boolean structure.

\begin{table}[htbp]
  \vspace{-25pt}
  \centering
  \caption{Performance comparison of \lref{pr:sAD} and \lref{pr:sAI}. All the run times 
  are in seconds, with a 600 seconds timeout on each problem. Here $\infty$ represents timeout.}
  \begin{tabular}{lc @{\hspace{1.2cm}} cc}
    \toprule
    \textbf{Problems} & \textbf{Invariant} & \multicolumn{2}{c}{\textbf{Proof time (s)}} \\
    \cmidrule{3-4}
    & & \textbf{sAI} & \textbf{sAD} \\
    \midrule
    Example~\ref{example} & false & 0.02 & \textbf{0.0046} \\
    Example~\ref{example-proof-1} & true & 0.0011 & 0.0007 \\
    Example~\ref{example-proof-2} & false & 0.0012 & 0.0006 \\
    Appendix~\ref{appendix:add-examples} Example~\ref{example:circle} & true & 1.52 & \textbf{0.55} \\
    Appendix~\ref{appendix:add-examples} Example~\ref{example:const} & true & 0.83 & \textbf{0.50} \\
    Appendix~\ref{appendix:add-examples} Example~\ref{example:open} & true & 1.82 & \textbf{0.47} \\
    Appendix~\ref{appendix:add-examples} Example~\ref{example:wien-bridge} & true & 5.34 & \textbf{2.76} \\
    \cite[Example~41]{DBLP:journals/jsc/GhorbalS22} & false & $\infty$ & \textbf{0.11} \\
    \cite[Example~42a]{DBLP:journals/jsc/GhorbalS22} & true & $\infty$ & \textbf{143.46} \\
    \cite[Example~42b]{DBLP:journals/jsc/GhorbalS22} & true & $\infty$ & \textbf{4.46} \\
    \bottomrule
  \end{tabular}
  \label{tab:runtime_comparison}
  \vspace{-25pt}
\end{table}

\paragraph{Summary.} These set of experiments demonstrate, the performance uplift 
of using the new complete proof rule \lref{pr:sAD}, over the existing complete proof rule 
\lref{pr:sAI}, when carrying out semialgebraic invariance proofs in \keymaera. The 
experiments undertaken involved problems with varying levels of complexity in terms 
of polynomial degree, number of polynomial terms, and their boolean structure, taken 
from the literature.
\vspace{-8pt}
\section{Conclusion}
\vspace{-5pt}
In this paper, we presented a complete axiomatization of semialgebraic invariance 
in differential dynamic logic (\dL). We introduced the logical characterization of 
local egress, which encompasses all the states satisfying a semialgebraic formula 
from where the solutions to differential equations cannot progress without violating 
the semialgebraic formula. Egress formulas characterizing local egress properties 
are also shown to be complete. Moreover, we also showed how local egress enables utilizing 
topological properties in order to syntactically simplify and decide certain arithmetic, 
making ODE invariance proofs more efficient, which was further bolstered by the 
experiments conducted in the theorem prover \keymaera, demonstrating the efficiency 
gains.

\begin{credits}
  \paragraph{\ackname} This work was funded by the Deutsche Forschungsgemeinschaft (DFG, German
Research Foundation) – SFB 1608 – 501798263.
\end{credits}

%
%
%
\bibliographystyle{splncs04}
\bibliography{references}

\appendix

\section{\dL Proof Calculus}

The lemmas listed in this Appendix give a brief list of \dL's sound axioms and proof rules for 
reference. We primarily look at the axioms and proof rules 
for reasoning about differential equations. The complete proof calculus 
for hybrid systems along with its soundness proofs can be found elsewhere \cite{DBLP:conf/lics/Platzer12b,DBLP:journals/jar/Platzer17,Platzer18,DBLP:journals/jacm/PlatzerT20}.

\subsection{Base Calculus}\label{appendix:base-calculus}

The following lemma states the base axioms and proof rules of \dL, which are standard 
for modal and dynamic logics.

\begin{lemma}[Base Axioms and Proof Rules]\label{lemma:base-calculus}
  \begin{align*}
    \axtag{ax:K} \quad & \lquote{ax:K} && \axtag{ax:V} \quad \lquote{ax:V} \quad (\lside{ax:V}) \\
    \axtag{ax:DiaDual} \quad & \lquote{ax:DiaDual} 
    && \axtag{G} \hspace{4pt}
    \vcenter{\hbox{%
    \AxiomC{$\vdash \phi$}
    \UnaryInfC{$\Gamma \vdash [\alpha]\phi$}
    \DisplayProof
    }}
  \end{align*}
\end{lemma}
\begin{proof}
  The soundness proofs of these axioms and proof rules can be found elsewhere \cite{DBLP:journals/jar/Platzer17,Platzer18}.
  \qed
\end{proof}

Lemma~\ref{lemma:differential-axioms} lists the \emph{differential axioms} of \dL. 
These sound axioms enable deductive verification of ODE properties, which serve as 
an essential tool for the analytic completeness of ODE invariance in \dL \cite{DBLP:journals/jacm/PlatzerT20}.

\begin{lemma}[Differential axioms of \dL]\label{lemma:differential-axioms}
  The following axioms enable sound reasoning of differential equations.
  \begin{align*}
    \axtag{ax:DW} & \quad \lquote{ax:DW} \\
    \axtag{ax:DX} & \quad \lquote{ax:DX} \qquad (\lside{ax:DX}) \\
    \axtag{ax:DMP} & \quad \lquote{ax:DMP} \\
    \axtag{ax:DI_equal} & \quad \lquote{ax:DI_equal} \\
    \axtag{ax:DI_inequal} & \quad \lquote{ax:DI_inequal} \\
    \axtag{ax:DC} & \quad \lquote{ax:DC} \\
    \axtag{ax:DG} & \quad \lquote{ax:DG}
  \end{align*}
\end{lemma}
\begin{proof}
  Soundness proofs of differential axioms of \dL are presented elsewhere \cite{DBLP:journals/jar/Platzer17,Platzer18,DBLP:journals/jacm/PlatzerT20}.
  \qed
\end{proof}

\subsection{Extended Axioms}\label{appendix:extended-axioms}

Lemma~\ref{lem:derived-axioms} lists some standard derived \dL axioms and proof rules that are 
derived from the previously stated base axioms. These will come in handy throughout 
the proofs and derivations presented in this paper.

\begin{lemma}[Derived Axioms and Proof Rules]\label{lem:derived-axioms}
  \begin{align*}
    & \axtag{dW} \hspace{4pt}
    \vcenter{\hbox{%
    \AxiomC{$Q \vdash \phi$}
    \UnaryInfC{$\Gamma \vdash \fBox[\ode{x}{f(x)}[Q]][\phi]$}
    \DisplayProof
    }} 
    && \axtag{ax:box_and} \quad \lquote{ax:box_and} \\
    & \axtag{pr:M[']} \hspace{4pt}
    \vcenter{\hbox{%
    \AxiomC{$Q, \psi \vdash \phi$}
    \AxiomC{$\Gamma \vdash \fBox[\ode{x}{f(x)}[Q]][\psi]$}
    \BinaryInfC{$\Gamma \vdash \fBox[\ode{x}{f(x)}[Q]][\phi]$}
    \DisplayProof
    }}
  \end{align*}
\end{lemma}
\begin{proof}
  The proof of these derived axioms and proof rules can be found elsewhere \cite{Platzer18,DBLP:journals/jacm/PlatzerT20}.
\end{proof}

Now we move on to the extended axioms, which extend the base \dL axioms to internalize 
standard properties of solutions of ODEs, like existence, uniqueness, and continuity. 
We also give the axiom internalizing the \emph{real induction} principle 
\cite{clark2019instructor}, which serve as the backbone for the completeness results.

\begin{lemma}[Existence, uniqueness, and continuity]\label{lem:exist-uniq-cont}
  The following sound \dL axioms internalize standard properties of ODEs like, continuous 
  existence of solutions, uniqueness of solutions, and differential adjoints. 
  Variables $y$ are fresh in \lref{ax:Cont} and \lref{ax:Dadj}.
  \begin{align*}
    \axtag{ax:Uniq} \quad & \lquote{ax:Uniq} \\
    \axtag{ax:Cont} \quad & \lquote{ax:Cont} \\
    \axtag{ax:Dadj} \quad & \lquote{ax:Dadj}
  \end{align*}
\end{lemma}
\begin{proof}
  Soundness proofs of these axioms can be found in \cite[Lemma~A.1]{DBLP:journals/jacm/PlatzerT20}. \qed
\end{proof}

The following axioms are derived from Lemma~\ref{lem:exist-uniq-cont}, and serve 
as crucial tools for the proofs shown in Appendix~\ref{appendix:proofs}.

\begin{corollary}[Initial state inclusion]
  The following initial state inclusion in local progress axiom \lref{ax:Init} derives 
  in \dL. The variables $y$ are fresh in the ODE $x' = f(x)$.
  \[\axtag{ax:Init} \quad \lquote{ax:Init}\]
\end{corollary}
\begin{proof}
  The proof can be found in \cite[Corollary~A.5]{DBLP:journals/jacm/PlatzerT20}.
\end{proof}
\begin{corollary}
  The following reflection axioms derive from \lref{ax:Dadj}.
  \begin{align*}
    \axtag{ax:rflDia} \quad & \lquote{ax:rflDia} \\
    \axtag{ax:rfl} \quad & \lquote{ax:rfl}
  \end{align*}
\end{corollary}
\begin{proof}
  The proofs of the axioms can be found in \cite[Corollary~A.7]{DBLP:journals/jacm/PlatzerT20}. \qed
\end{proof}

Now we give the axiom that internalizes the \emph{real induction} principle \cite{clark2019instructor} 
in \dL. Axiom \lref{ax:RI&} is the generalized version of axiom \lref{ax:RI}, which 
also takes into account an arbitrary domain constraint $Q$.

\begin{lemma}[Real induction]\label{lem:RI&}
  The real induction axiom \lref{ax:RI&} in \dL is based on the real induction 
  principle \cite{clark2019instructor}. Variables 
  $y$ is fresh in $\fBox[\ode{x}{f(x)}[Q]][P]$.
  \begin{align*}
    \axtag{ax:RI&} \quad &\fBox[\ode{x}{f(x)}[Q]][P] \Liff \forall y \fBox[\ode{x}{f(x)}[Q \Land (P \Lor x = y)]][(x = y \Limplies \\ 
    & P \Land (\fDia[\ode{x}{f(x)}[Q \Lor x = y]][x \neq y] \Limplies \fDia[\ode{x}{f(x)}[P \Lor x = y]][x \neq y]))]
  \end{align*}
\end{lemma}
\begin{proof}[Implies Lemma~\ref{lem:RI}]
  The proof of axiom \lref{ax:RI&} utilizes the real induction principle \cite{clark2019instructor} and can 
  be found in \cite[Lemma~A.2]{DBLP:journals/jacm/PlatzerT20}. \qed
\end{proof}

\section{Proofs}
\phantomsection
\label{appendix:proofs}

This appendix gives the proofs of the derived axioms and proof rules presented 
in the paper, including the completeness proofs of axiom \lref{ax:SAD} and 
proof rule \lref{pr:sAD}.
Axiom \lref{ax:SAD} is derived syntactically in \dL, which proves the completeness 
of proof rule \lref{pr:sAD}. This syntactic approach to proving completeness shows 
the proving power and versatility of the \dL proof calculus. Moreover, this syntactic 
nature of the proofs enable implementing such axioms and proof rules in foundational 
theorem provers as tactics, on top of a relatively small soundness critical core, 
like in the case of \keymaera \cite{DBLP:conf/cade/FultonMQVP15}.

\subsection{Local Progress and Local Egress}
\phantomsection
\label{appendix:lple}

\subsubsection{Negated semialgebraic progress formula.} Here we give the proof of 
the arithmetic equivalence $(\dot{\Lnot P})^{(*)} \Liff \Lnot (\dot{P}^{(*)})$ of 
negated semialgebraic progress formulas.

\begin{proof}[Lemma~\ref{lem:negated-progress}]
   For a semialgebraic formula $P$ in normal form (\ref{eq:semialgebraic-formula}) 
   assume there also exists its negation in the following form:
   \[\Lnot P \equiv \bigvee^{N}_{i=0}\left(\bigwedge^{a(i)}_{j=0} q_{ij} \geq 0 \Land \bigwedge^{b(i)}_{j=0} \tilde{q}_{ij} > 0\right)\]
   Now we negate $P$ from (\ref{eq:semialgebraic-formula}),
   \begin{equation}\label{eq:not-p}
    \Lnot P \Liff \bigwedge^{M}_{i=0}\left(\bigvee^{m(i)}_{j=0} -p_{ij} > 0 \Lor \bigvee^{n(i)}_{j=0} -\tilde{p}_{ij} \geq 0\right)
   \end{equation}
   Next we take the progress formula for $P$ and negate on both sides of the equivalence,
   \[\Lnot (\dot{P}^{(*)}) \Liff \bigwedge^{M}_{i=0}\left(\bigvee^{m(i)}_{j=0} \Lnot(\dot{p}_{ij}^{(*)} \geq 0) \Lor \bigvee^{n(i)}_{j=0} \Lnot(\dot{\tilde{p}}_{ij}^{(*)} > 0) \right)\]
   We apply the negation to the formulas inside the parenthesis and then rewrite them in the 
   following fashion.
   \begin{equation}\label{eq:not-p*}
    \Lnot (\dot{P}^{(*)}) \Liff \bigwedge^{M}_{i=0}\left(\bigvee^{m(i)}_{j=0} (-\dot{p}_{ij})^{(*)} > 0 \Lor \bigvee^{n(i)}_{j=0} (-\dot{\tilde{p}}_{ij})^{(*)} \geq 0 \right)
   \end{equation}
   After comparing (\ref{eq:not-p}) and (\ref{eq:not-p*}), we can see that both 
   have a similar conjunctive normal form (CNF) shape. After distributing the outer 
   conjunction in the inner disjunctions in (\ref{eq:not-p}) we obtain the following:
   \[\Lnot P \equiv \bigvee^{N}_{i=0}\left(\bigwedge^{a(i)}_{j=0} q_{ij} \geq 0 \Land \bigwedge^{b(i)}_{j=0} \tilde{q}_{ij} > 0\right)\]
   for some indices $N, a(i), b(i)$ and polynomial terms $q_{ij}, \tilde{q}_{ij}$. 
   Continuing, we distribute the outer conjunction in the inner conjunctions of 
   (\ref{eq:not-p*}) similarly to obtain:
   \[\Lnot P \equiv \bigvee^{N}_{i=0}\left(\bigwedge^{a(i)}_{j=0} \dot{q}_{ij} \geq 0 \Land \bigwedge^{b(i)}_{j=0} \dot{\tilde{q}}_{ij} > 0\right)\]
   Using the above obtained normal form for $\Lnot P$ along with the other equivalences 
   obtained, we derive the required equivalence:
   \[\Lnot(\dot{P}^{(*)}) \Liff (\dot{\Lnot P})^{(*)}\] \qed
\end{proof}

\subsubsection{Local egress progress.} The local egress and progress relation axiom \lref{ax:LEP}
is proved here. This axiom shows the relation between the two properties, and also 
shows how local egress is not exactly the dual of local progress.

\begin{proof}[Lemma~\ref{lem:LEP}]
  The inner equivalence of axiom \lref{ax:LEP} is proven syntactically in both the 
  directions separately. In the $``\to"$ direction, the propositional tautology 
  $(P \Limplies Q) \Liff \Lnot(P \Land \Lnot Q)$ is used along with \lref{notR} to move 
  the succedent into the antecedent. Next, \lref{ax:LP_dual_forward} moves the negation 
  to the domain constraint, then \lref{notL} and \lref{andR} close the branch.
  \begin{sequentproof}
    \ax*[andR]{P, \fDia[\ode{x}{f(x)}[\Lnot P]][\bigcirc]}{P \Land \fDia[\ode{x}{f(x)}[\Lnot P]][\bigcirc]}
    \un[ax:LP_dual_forward,notL]{\Lnot (P \Land \fDia[\ode{x}{f(x)}[\Lnot P]][\bigcirc]), P, \Lnot \fDia[\ode{x}{f(x)}[P]][\bigcirc]}{false}
    \un[notR]{\Lnot (P \Land \fDia[\ode{x}{f(x)}[\Lnot P]][\bigcirc])}{\Lnot (P \Land \Lnot \fDia[\ode{x}{f(x)}[P]][\bigcirc])}
    \un[Real]{\Lnot (P \Land \fDia[\ode{x}{f(x)}[\Lnot P]][\bigcirc])}{P \Limplies \fDia[\ode{x}{f(x)}[P]][\bigcirc]}
  \end{sequentproof}
  In the $``\leftarrow"$ direction, the negation is distributed using De Morgan's laws, 
  then \lref{ax:LP_dual_complete} replaces the negated local progress modality of $\Lnot P$ 
  into local progress modality of $P$. Rewriting the succedent with the propositional 
  tautology $(P \Limplies Q) \Liff (\Lnot P \Lor Q)$, along with \lref{implR}, \lref{implL} 
  finishes the proof.
  \begin{sequentproof}
    \ax*[implR,implL]{P \Limplies \fDia[\ode{x}{f(x)}[P]][\bigcirc]}{P \Limplies \fDia[\ode{x}{f(x)}[P]][\bigcirc]}
    \un[Real]{P \Limplies \fDia[\ode{x}{f(x)}[P]][\bigcirc]}{\Lnot P \Lor \fDia[\ode{x}{f(x)}[P]][\bigcirc]}
    \un[ax:LP_dual_complete]{P \Limplies \fDia[\ode{x}{f(x)}[P]][\bigcirc]}{\Lnot P \Lor \Lnot \fDia[\ode{x}{f(x)}[\Lnot P]][\bigcirc]}
    \un[Real]{P \Limplies \fDia[\ode{x}{f(x)}[P]][\bigcirc]}{\Lnot (P \Land \fDia[\ode{x}{f(x)}[\Lnot P]][\bigcirc])}
  \end{sequentproof}
  \qed
\end{proof}

\subsubsection{Local egress completeness.} Here we give the completeness proof of 
the local egress axiom \lref{ax:LE}.
\begin{proof}[Lemma~\ref{lem:LE-completeness}]
  The inner equivalence of the axiom \lref{ax:LE} is proven by first negating on both 
  sides of the equivalence, then applying \lref{ax:LEP}, 
  which equivalently replaces the local egress property to local progress property. Next, 
  by an application of \lref{ax:LP}, the local progress modality is replaced by its 
  equivalent local progress formula. Finally, the proof is completed using \lref{Real} 
  for the propositional tautology $(P \Limplies Q) \Liff (\Lnot P \Lor Q)$ and the 
  provable arithmetic $(\dot{\Lnot P})^{(*)} \Liff \Lnot (\dot{P})^{(*)}$ by Proposition~\ref{lem:negated-progress}.
  \begin{sequentproof}
    \ax*{x=y}{\Lnot P \Lor \dot{P}^{(*)} \Liff \Lnot P \Lor \dot{P}^{(*)}}
    \un[Real]{x=y}{\Lnot(P \Land (\dot{\Lnot P})^{(*)}) \Liff (P \Limplies \dot{P}^{(*)})}
    \un[ax:LP]{x=y}{\Lnot(P \Land (\dot{\Lnot P})^{(*)}) \Liff (P \Limplies \fDia[\ode{x}{f(x)}[P]][\bigcirc])}
    \un[ax:LEP]{x=y}{\Lnot(P \Land (\dot{\Lnot P})^{(*)}) \Liff \Lnot (P \Limplies \fDia[\ode{x}{f(x)}[\Lnot P]][\bigcirc])}
    \un[notR,notL]{x=y}{(P \Land \fDia[\ode{x}{f(x)}[\Lnot P]][\bigcirc]) \Liff (P \Land (\dot{\Lnot P})^{(*)})}
  \end{sequentproof}
  \qed
\end{proof}

\subsection{Semialgebraic Anti-Departure}
\phantomsection
\label{appendix:sad}

Now we give the completeness proof of semialgebraic invariance using the local egress 
characterizations. The completeness proof is shown by syntactically deriving the 
axiom \lref{ax:SAD&} using the \dL proof calculus in both directions.

\begin{theorem}[Complete semialgebraic anti-departure with domain]\label{thm:SAD&}
  The complete semialgebraic anti-departure axiom \lref{ax:SAD&} with 
  semialgebraic domain constraints derives from \lref{ax:RI&}, \lref{ax:Uniq}, 
  \lref{ax:Cont}, \lref{ax:LE}, \lref{ax:LP}, and \lref{ax:Dadj} for semialgebraic formulas $P$ and $Q$.
  \begin{align*}
    \axtag{ax:SAD&} \quad & \forall x(P \Limplies \fBox[\ode{x}{f(x)}[Q]][P]) \Liff \\ 
    & \underbrace{\forall x\Lnot (P \Land Q \Land \dot{Q}^{(*)} \Land (\dot{\Lnot P})^{(*)})}_{\textup{\textcircled{a}}} \Land \underbrace{\forall x\Lnot (\Lnot P \Land Q \Land \dot{Q}^{-(*)} \Land \dot{P}^{-(*)})}_{\textup{\textcircled{b}}}
  \end{align*}
\end{theorem}
\begin{proof}[Implies Theorem~\ref{thm:SAD}]
  The completeness of the axiom \lref{ax:SAD&} is proven in both directions separately. 
  The two conjuncts on the RHS of the equivalence are abbreviated as \textcircled{a} 
  and \textcircled{b}, respectively.

  \paragraph{$(\leftarrow)$} In the backward direction, we begin by first resolving 
  the universal quantifier on the succedent using \lref{allR}. After some propositional 
  rewriting we are left with the formulas $P$, and the first-order \textcircled{a} 
  and \textcircled{b}, which are universally quantified over the variables $x$, 
  evolved by the ODE $x' = f(x)$.
  \begin{sequentproof}[align]
    \ax[]{\textup{\textcircled{a}}, \textup{\textcircled{b}}, P}{\fBox[\ode{x}{f(x)}[Q]][P]}
    \un[allR,implR]{\textup{\textcircled{a}}, \textup{\textcircled{b}}}{\forall x(P \Limplies \fBox[\ode{x}{f(x)}[Q]][P])}
  \end{sequentproof}

  Continuing with the derivation with an application of the real induction axiom \lref{ax:RI&} 
  to the succedent. The resulting right conjunct in the post-condition under box modality 
  is abbreviated as $R \equiv \fDia[\ode{x}{f(x)}[Q]][\bigcirc] \Limplies \fDia[\ode{x}{f(x)}[P]][\bigcirc]$. 
  A \lref{allR} resolves the resulting universal quantifier, and the post condition is 
  rewritten to the propositional tautology $P \Land R \Liff P \Land (P \Limplies R)$ 
  with \lref{pr:M[']}. The two conjuncts are then split using \lref{[]and} and \lref{andR}, 
  which results in the two premises with 
  $\textup{\textcircled{c}} \equiv \fBox[\ode{x}{f(x)}[Q \Land (P \Lor x=y)]][(x=y \Limplies P)]$ and 
  $\textup{\textcircled{d}} \equiv \fBox[\ode{x}{f(x)}[Q \Land (P \Lor x=y)]][(x=y \Land P \Limplies R)]$ in 
  the succedents.
  \begin{sequentproof}
    \ax{\textup{\textcircled{a}, \textcircled{b}}, P}{\textup{\textcircled{c}}}
    \ax{\textup{\textcircled{a}, \textcircled{b}}, P}{\textup{\textcircled{d}}}
    \bi[[]and,andR]{\textup{\textcircled{a}, \textcircled{b}}, P}{\fBox[\ode{x}{f(x)}[Q \Land (P \Lor x=y)]][(x=y \Limplies P \Land (x=y \Land P \Limplies R))]}
    \un[pr:M[']]{\textup{\textcircled{a}, \textcircled{b}}, P}{\fBox[\ode{x}{f(x)}[Q \Land (P \Lor x=y)]][(x=y \Limplies P \Land R)]}
    \un[allR]{\textup{\textcircled{a}, \textcircled{b}}, P}{\forall y \fBox[\ode{x}{f(x)}[Q \Land (P \Lor x=y)]][(x=y \Limplies P \Land R)]}
    \un[ax:RI&]{\textup{\textcircled{a}, \textcircled{b}}, P}{\fBox[\ode{x}{f(x)}[Q]][P]}
  \end{sequentproof}
  Continuing with the right premise with \textcircled{d} in the succedent, we 
  use weakening using \lref{dW} to get rid of the ODE and bring $Q$ in the antecedent, 
  observe that formulas \textcircled{a} and \textcircled{b} are soundly kept in the 
  context as they are quantified. 
  Unfolding $R$ along with application of \lref{implR} and \lref{andL} results in 
  everything being pushed to the antecedent except for the local progress modality of $P$.
  \begin{sequentproof}
    \ax{\textup{\textcircled{a}, \textcircled{b}}, x=y, P, Q, \fDia[\ode{x}{f(x)}[Q]][\bigcirc]}{\fDia[\ode{x}{f(x)}[P]][\bigcirc]}
    \un[implR,andL]{\textup{\textcircled{a}, \textcircled{b}}, Q}{(x=y \Land P \Limplies R)}
    \un[dW]{\textup{\textcircled{a}, \textcircled{b}}, P}{\fBox[\ode{x}{f(x)}[Q \Land (P \Lor x=y)]][(x=y \Land P \Limplies R)]}
  \end{sequentproof}
  From there, an application of \lref{ax:LP} and \lref{ax:LP_dual_complete} 
  replaces the local progress modality of $Q$ with its local progress formula in 
  the antecedent and dualized local progress modality of $P$ in the succedent, 
  respectively. Next, with \lref{notR} the outer negation in the dualized local 
  progress modality of $P$ is removed and brought to the antecedent, after which 
  \lref{ax:LE} is applied to obtain the local egress formula $(P \Land (\dot{\Lnot P})^{(*)})$.
  With a \lref{cut}, \lref{andR} the formula $(P \Land Q \Land \dot{Q}^{(*)} \Land (\dot{\Lnot P})^{(*)})$ 
  is introduced in the antecedent, followed by an application of \lref{notL} to 
  move it to the succedent. After unfolding \textcircled{a} and resolving its 
  universal quantifier, an application of \lref{id} closes the branch.
  \begin{sequentproof}
    \ax*[allL,id]{\textup{\textcircled{b}}, \forall x\Lnot (P \Land Q \Land \dot{Q}^{(*)} \Land (\dot{\Lnot P})^{(*)})}{\Lnot (P \Land Q \Land \dot{Q}^{(*)} \Land (\dot{\Lnot P})^{(*)})}
    \un[cut,andR,notL]{\textup{\textcircled{a}, \textcircled{b}}, Q, \dot{Q}^{(*)},(P \Land (\dot{\Lnot P})^{(*)})}{false}
    \un[notR,ax:LE]{\textup{\textcircled{a}, \textcircled{b}}, P, Q, \dot{Q}^{(*)}}{\Lnot \fDia[\ode{x}{f(x)}[\Lnot P]][\bigcirc]}
    \un[ax:LP,ax:LP_dual_complete]{\textup{\textcircled{a}, \textcircled{b}}, x=y, P, Q, \fDia[\ode{x}{f(x)}[Q]][\bigcirc]}{\fDia[\ode{x}{f(x)}[P]][\bigcirc]}
  \end{sequentproof}

  Coming back to the left premise with \textcircled{c} in the succedent, the derivation 
  is split into two branches using \lref{orL}, with \textcircled{e} $\equiv$ \textcircled{f} $\equiv \fBox[\ode{x}{f(x)}[Q \Land (P \Lor x=y)]][(x=y \Limplies P)]$ 
  in the succedents, after introducing the assumption $x=y \Lor x \neq y$ using \lref{cut}.
  \begin{sequentproof}[align]
    \ax{\textup{\textcircled{a}, \textcircled{b}}, x=y, P}{\textup{\textcircled{e}}}
    \ax{\textup{\textcircled{a}, \textcircled{b}}, x \neq y, P}{\textup{\textcircled{f}}}
    \bi[orL]{\textup{\textcircled{a}, \textcircled{b}}, x=y \Lor x \neq y, P}{\fBox[\ode{x}{f(x)}[Q \Land (P \Lor x=y)]][(x=y \Limplies P)]}
    \un[cut]{\textup{\textcircled{a}, \textcircled{b}}, P}{\fBox[\ode{x}{f(x)}[Q \Land (P \Lor x=y)]][(x=y \Limplies P)]}
  \end{sequentproof}
  Following from the resulting left premise with $x=y$ in the antecedent and 
  \textcircled{e} in the succedent, observe 
  that variables $y$ are constant, meaning they are not evolved by the ODE $x' = f(x)$, 
  so any post-condition $P(y)$ will be true after the box modality if it was true 
  initially. We close this branch by adding $P(y)$ in the antecedent and in the post-condition 
  of the box modality with \lref{cut} and \lref{pr:M[']} respectively, followed by 
  \lref{ax:V}.
  \begin{sequentproof}
    \ax*[ax:V]{\textup{\textcircled{a}, \textcircled{b}}, P(y)}{\fBox[\ode{x}{f(x)}[Q \Land (P \Lor x=y)]][P(y)]}
    \un[cut,pr:M[']]{\textup{\textcircled{a}, \textcircled{b}}, x=y, P}{\fBox[\ode{x}{f(x)}[Q \Land (P \Lor x=y)]][(x=y \Limplies P)]}
  \end{sequentproof}
  Now continuing with the right premise with $x \neq y$ in the antecedent and \textcircled{f} 
  in the succedent. We use the \lref{ax:rflDia} axiom to reverse the flow of the ODE 
  after dualizing the box modality, followed by a \lref{pr:dRWDia} step that weakens 
  the post-condition.
  \begin{sequentproof}
    \ax{\textup{\textcircled{a}, \textcircled{b}}, x = y, \Lnot P, \fDia[\ode{x}{-f(x)}[Q \Land (P \Lor x=y)]][(x \neq y)]}{false}
    \un[pr:dRWDia]{\textup{\textcircled{a}, \textcircled{b}}, x = y, \Lnot P, \fDia[\ode{x}{-f(x)}[Q \Land (P \Lor x=y)]][(x \neq y \Land P)]}{false}
    \un[ax:rflDia]{\textup{\textcircled{a}, \textcircled{b}}, x \neq y, P, \fDia[\ode{x}{f(x)}[Q \Land (P \Lor x=y)]][(x=y \Land \Lnot P)]}{false}
    \un[ax:DiaDual,notR]{\textup{\textcircled{a}, \textcircled{b}}, x \neq y, P}{\fBox[\ode{x}{f(x)}[Q \Land (P \Lor x=y)]][(x=y \Limplies P)]}
  \end{sequentproof}
  With an application of \lref{ax:Uniq} we split the diamond modality in the antecedent 
  into two separate diamond modalities with $Q$ and $P \Lor x=y$ as the domain constraints. 
  Using \lref{ax:Init} $Q$ is added in the antecedent along with its $\bigcirc$ 
  modality.
  \begin{sequentproof}
    \ax[]{\textup{\textcircled{a}, \textcircled{b}}, x = y, \Lnot P, Q, \fDia[\ode{x}{-f(x)}[Q]][\bigcirc], \fDia[\ode{x}{-f(x)}[P]][\bigcirc]}{false}
    \un[ax:Init]{\textup{\textcircled{a}, \textcircled{b}}, x = y, \Lnot P, \fDia[\ode{x}{-f(x)}[Q]][x \neq y], \fDia[\ode{x}{-f(x)}[P]][\bigcirc]}{false}
    \un[ax:Uniq]{\textup{\textcircled{a}, \textcircled{b}}, x = y, \Lnot P, \fDia[\ode{x}{-f(x)}[Q \Land (P \Lor x=y)]][x \neq y]}{false}
  \end{sequentproof}
  From there, \lref{ax:LP} replaces the $\bigcirc$ modalities of $Q$ 
  with its progress formulas, and \lref{ax:LE} replaces the local egress 
  property of $P$ to its local egress formula. Next, \lref{cut} followed by 
  \lref{andR} adds $(\Lnot P \Land Q \Land \dot{Q}^{-(*)} \Land \dot{P}^{-(*)})$ 
  as an assumption, followed by \lref{notL}, which moves it to the succedent. Then 
  after unfolding \textcircled{b} along with resolving its universal quantifier, 
  the proof is completed by \lref{id}.
  \begin{sequentproof}
    \ax*[allL,id]{\textup{\textcircled{a}}, \forall x\Lnot(\Lnot P \Land Q \Land \dot{Q}^{-(*)} \Land \dot{P}^{-(*)})}{\Lnot(\Lnot P \Land Q \Land \dot{Q}^{-(*)} \Land \dot{P}^{-(*)})}
    \un[cut,andR,notL]{\textup{\textcircled{a}, \textcircled{b}}, Q, \dot{Q}^{-(*)}, (\Lnot P \Land \dot{P}^{-(*)})}{false}
    \un[ax:LP,ax:LE]{\textup{\textcircled{a}, \textcircled{b}}, x = y, \Lnot P, Q, \fDia[\ode{x}{-f(x)}[Q]][\bigcirc], \fDia[\ode{x}{-f(x)}[P]][\bigcirc]}{false}
  \end{sequentproof}

  \paragraph{$(\rightarrow)$} In the forward direction, the key insight is using a contrapositive argument 
  for simplification of the derivation. It begins by first applying \lref{andR} to 
  obtain two premises.
  \begin{sequentproof}
    \ax{\forall x(P \Limplies \fBox[\ode{x}{f(x)}[Q]][P])}{\textup{\textcircled{a}}}
    \ax{\forall x(P \Limplies \fBox[\ode{x}{f(x)}[Q]][P])}{\textup{\textcircled{b}}}
    \bi[andR]{\forall x(P \Limplies \fBox[\ode{x}{f(x)}[Q]][P])}{\textup{\textcircled{a}} \Land \textup{\textcircled{b}}}
  \end{sequentproof}
  
  We continue with the left premise (with \textcircled{a} in the succedent), dualizing 
  both sides with \lref{ax:DiaDual}, \lref{notL}, and \lref{notR} we obtain the 
  contraposition. Next, \lref{exL} Skolemizes the resulting existential quantifier 
  in the antecedent, the resulting $x$ is used to witness the existential 
  quantifier in the succedent, by an application of \lref{exR}.
  \begin{sequentproof}[align]
    \ax{Q, \dot{Q}^{(*)}, (P \Land (\dot{\Lnot P})^{(*)})}{\fDia[\ode{x}{f(x)}[Q]][\Lnot P]}
    \un[exR,andR]{Q, \dot{Q}^{(*)}, (P \Land (\dot{\Lnot P})^{(*)})}{\exists x(P \Land \fDia[\ode{x}{f(x)}[Q]][\Lnot P])}
    \un[exL,andL]{\exists x(P \Land Q \Land \dot{Q}^{(*)} \Land (\dot{\Lnot P})^{(*)})}{\exists x(P \Land \fDia[\ode{x}{f(x)}[Q]][\Lnot P])}
    \un[ax:DiaDual,notL,notR]{\forall x(P \Limplies \fBox[\ode{x}{f(x)}[Q]][P])}{\forall x (\Lnot (P \Land Q \Land \dot{Q}^{(*)} \Land (\dot{\Lnot P})^{(*)}))}
  \end{sequentproof}
  Next, an initial state assumption $(x=y)$ is added using a \lref{cut}, \lref{Real}, 
  and \lref{exL}. Both the local progress formula $\dot{Q}^{(*)}$ and local 
  egress formula $(P \Land (\dot{\Lnot P})^{(*)})$ are equivalently replaced by their 
  local progress modality and local egress property using axioms \lref{ax:LP} and 
  \lref{ax:LE} respectively.
  \begin{sequentproof}[align]
    \ax{x=y, P, Q, \fDia[\ode{x}{f(x)}[Q]][\bigcirc], \fDia[\ode{x}{f(x)}[\Lnot P]][\bigcirc]}{\fDia[\ode{x}{f(x)}[Q]][\Lnot P]}
    \un[ax:LP,ax:LE]{x=y, Q, \dot{Q}^{(*)}, (P \Land (\dot{\Lnot P})^{(*)})}{\fDia[\ode{x}{f(x)}[Q]][\Lnot P]}
    \un[exL]{\exists y(x=y), Q, \dot{Q}^{(*)}, (P \Land (\dot{\Lnot P})^{(*)})}{\fDia[\ode{x}{f(x)}[Q]][\Lnot P]}
    \un[cut,Real]{Q, \dot{Q}^{(*)}, (P \Land (\dot{\Lnot P})^{(*)})}{\fDia[\ode{x}{f(x)}[Q]][\Lnot P]}
  \end{sequentproof}
  The proof proceeds with replacing the local progress modality of $Q$ with the initial state 
  inclusion diamond modality using \lref{ax:Init}, along with unfolding the $\bigcirc$ 
  modality of $\Lnot P$.
  \begin{sequentproof}[align]
    \ax{\fDia[\ode{x}{f(x)}[Q \Land (\Lnot P \Lor x = y)]][x \neq y]}{\fDia[\ode{x}{f(x)}[Q]][\Lnot P]}
    \un[ax:Uniq]{P, \fDia[\ode{x}{f(x)}[Q]][x \neq y], \fDia[\ode{x}{f(x)}[\Lnot P \Lor x = y]][x \neq y]}{\fDia[\ode{x}{f(x)}[Q]][\Lnot P]}
    \un[ax:Init]{x=y, P, Q, \fDia[\ode{x}{f(x)}[Q]][\bigcirc], \fDia[\ode{x}{f(x)}[\Lnot P]][\bigcirc]}{\fDia[\ode{x}{f(x)}[Q]][\Lnot P]}
  \end{sequentproof}
  Using the propositional tautology $Q \Land (\Lnot P \Lor x = y) \Limplies (x \neq y \Limplies \Lnot P)$ 
  the post condition of the diamond modality in the antecedent is strengthened to $\Lnot P$ 
  by applying \lref{ax:KDia} and \lref{dW}. A \lref{pr:dRWDia} step using the 
  propositional tautology $Q \Land (\Lnot P \Lor x=y) \Limplies Q$ closes the branch.
  \begin{sequentproof}
    \ax*[pr:dRWDia]{\fDia[\ode{x}{f(x)}[Q \Land (\Lnot P \Lor x = y)]][\Lnot P]}{\fDia[\ode{x}{f(x)}[Q]][\Lnot P]}
    \un[ax:KDia,dW]{\fDia[\ode{x}{f(x)}[Q \Land (\Lnot P \Lor x = y)]][x \neq y]}{\fDia[\ode{x}{f(x)}[Q]][\Lnot P]}
  \end{sequentproof}

  Now we continue with the right premise, with \textcircled{b} in the succedent. 
  The proof begins with an application of \lref{ax:rfl} to reflect the antecedent into 
  the backward flow. Continuing with an application of \lref{ax:DiaDual}, \lref{notL}, and \lref{notR} 
  we obtain contraposition, followed by \lref{exL}, \lref{exR}, and \lref{andR} the 
  resulting existential quantifiers are resolved.
  \begin{sequentproof}[align]
    \ax{Q, \dot{Q}^{-(*)}, (\Lnot P \Land \dot{P}^{-(*)})}{\fDia[\ode{x}{-f(x)}[Q]][P]}
    \un[exL,exR,andR]{\exists x(\Lnot P \Land Q \Land \dot{Q}^{-(*)} \Land \dot{P}^{-(*)})}{\exists x(\Lnot P \Land \fDia[\ode{x}{-f(x)}[Q]][P])}
    \un[ax:DiaDual,notL,notR]{\forall x(\Lnot P \Limplies \fBox[\ode{x}{-f(x)}[Q]][\Lnot P])}{\forall x (\Lnot (\Lnot P \Land Q \Land \dot{Q}^{-(*)} \Land (\dot{P})^{-(*)}))}    
    \un[ax:rfl]{\forall x(P \Limplies \fBox[\ode{x}{f(x)}[Q]][P])}{\forall x (\Lnot (\Lnot P \Land Q \Land \dot{Q}^{-(*)} \Land (\dot{P})^{-(*)}))}
  \end{sequentproof}
  From here the proof follows similar arguments as the proof the left premise. An 
  initial state assumption $(x=y)$ is added, then axioms \lref{ax:LP}, \lref{ax:LE}, \lref{ax:Init}, 
  \lref{ax:Uniq}, and finally rule \lref{pr:dRWDia} closes the branch.
  \begin{sequentproof}[align]
    \ax*[pr:dRWDia]{\fDia[\ode{x}{-f(x)}[Q \Land (P \Lor x = y)]][P]}{\fDia[\ode{x}{-f(x)}[Q]][P]}
    \un[ax:KDia,dW]{\fDia[\ode{x}{-f(x)}[Q \Land (P \Lor x = y)]][x \neq y]}{\fDia[\ode{x}{-f(x)}[Q]][P]}
    \un[ax:Init,ax:Uniq]{x=y, \Lnot P, Q, \fDia[\ode{x}{-f(x)}[Q]][\bigcirc], \fDia[\ode{x}{-f(x)}[P]][\bigcirc]}{\fDia[\ode{x}{-f(x)}[Q]][P]}
    \un[ax:LP,ax:LE]{x=y, Q, \dot{Q}^{-(*)}, (\Lnot P \Land \dot{P}^{-(*)})}{\fDia[\ode{x}{-f(x)}[Q]][P]}
    \un[exL]{\exists y(x=y), Q, \dot{Q}^{-(*)}, (\Lnot P \Land \dot{P}^{-(*)})}{\fDia[\ode{x}{-f(x)}[Q]][P]}
    \un[cut,Real]{Q, \dot{Q}^{-(*)}, (\Lnot P \Land \dot{P}^{-(*)})}{\fDia[\ode{x}{-f(x)}[Q]][P]}
  \end{sequentproof}
  This concludes the proof of completeness of the axiom \lref{ax:SAD&}. \qed
\end{proof}

Now we derive the complete proof rule \lref{pr:sAD&} syntactically using axiom 
\lref{ax:SAD} in the \dL proof calculus.

\begin{corollary}[Semialgebraic anti-departure with domain]\label{cor:sAD&}
  The semialgebraic anti-departure proof rule \lref{pr:sAD&} with arbitrary 
  semialgebraic domain constraint $Q$ derives from \lref{ax:RI&}, \lref{ax:Init}, 
  \lref{ax:Uniq}, \lref{ax:LE}, and \lref{LP}.

  \begin{prooftree}
    \AxiomC{$\vdash \Lnot (P \Land Q \Land \dot{Q}^{(*)} \Land (\dot{\Lnot P})^{(*)})$}
    \AxiomC{$\vdash \Lnot (\Lnot P \Land Q \Land \dot{Q}^{-(*)} \Land \dot{P}^{-(*)})$}
    \LeftLabel{\axtag{pr:sAD&} \quad}
    \BinaryInfC{$P \vdash \fBox[\ode{x}{f(x)}[Q]][P]$}
  \end{prooftree}
\end{corollary}
\begin{proof}[Implies Corollary~\ref{cor:sAD}]
  We begin with the proof by cutting in $P \to \fBox[\ode{x}{f(x)}[Q]][P]$ into the 
  antecedent using a \lref{cut} resulting in two branches, where 
  \textcircled{a} $\equiv P \to \fBox[\ode{x}{f(x)}[Q]][P]$.
  \begin{sequentproof}
    \ax[]{P, P \to \fBox[\ode{x}{f(x)}[Q]][P]}{\fBox[\ode{x}{f(x)}[Q]][P]}
    \ax[]{}{\textup{\textcircled{a}}}
    \bi[cut]{P}{\fBox[\ode{x}{f(x)}[Q]][P]}
  \end{sequentproof}

  Following from the left premise, we apply \lref{implL}, which results in two branches 
  that are closed using \lref{id}.
  \begin{sequentproof}
    \ax*[id]{P}{P, \fBox[\ode{x}{f(x)}[Q]][P]}
    \ax*[id]{P, \fBox[\ode{x}{f(x)}[Q]][P]}{\fBox[\ode{x}{f(x)}[Q]][P]}
    \bi[implL]{P, P \to \fBox[\ode{x}{f(x)}[Q]][P]}{\fBox[\ode{x}{f(x)}[Q]][P]}
  \end{sequentproof}

  Now continuing with the open right premise \textcircled{a}, we proceed by applying 
  axiom \lref{ax:SAD&}, after which the required premises are derived by applying 
  \lref{allR} followed by \lref{andR}, hence concluding the proof.
  \begin{sequentproof}
    \ax[]{}{\Lnot (P \Land Q \Land \dot{Q}^{(*)} \Land (\dot{\Lnot P})^{(*)})}
    \ax[]{}{\Lnot (\Lnot P \Land Q \Land \dot{Q}^{-(*)} \Land \dot{P}^{-(*)})}
    \bi[allR,andR]{}{\forall x\Lnot (P \Land Q \Land \dot{Q}^{(*)} \Land (\dot{\Lnot P})^{(*)}) \Land \forall x\Lnot (\Lnot P \Land Q \Land \dot{Q}^{-(*)} \Land \dot{P}^{-(*)})}
    \un[ax:SAD&]{}{P \to \fBox[\ode{x}{f(x)}[Q]][P]}
  \end{sequentproof}
  \qed
\end{proof}

As a direct corollary, the existing complete \dL proof rule \lref{pr:sAI&} for 
proving semialgebraic invariants with semialgebraic domain constraints is obtained 
using \lref{pr:sAD&}.

\begin{corollary}[Semialgebraic invariants with domain]\label{cor:sAI&}
  The semialgebraic invariants with semialgebraic domain constraint $Q$ proof rule \lref{pr:sAI&}
  is derivable from \lref{pr:sAD&}.
  \begin{prooftree}
    \AxiomC{$P, Q, \dot{Q}^{(*)} \vdash \dot{P}^{(*)}$}
    \AxiomC{$\Lnot P, Q, \dot{Q}^{-(*)} \vdash  (\dot{\Lnot P})^{-(*)}$}
    \LeftLabel{\axtag{pr:sAI&} \quad}
    \BinaryInfC{$P \vdash \fBox[\ode{x}{f(x)}[Q]][P]$}
  \end{prooftree}
\end{corollary}
\begin{proof}[Implies Corollary~\ref{cor:sAI}]
  The proof starts by an application of \lref{pr:sAD&} resulting in two branches. 
  The two premises of \lref{pr:sAI&} are derived by a simultaneous application of 
  \lref{notR}, \lref{andL}, followed by \lref{Real}, which interchanges negation 
  using the provable arithmetic $(\dot{\Lnot P})^{(*)} \Liff \Lnot (\dot{P})^{(*)}$ 
  by Proposition~\ref{lem:negated-progress}, 
  and finally \lref{notL} on both the branches.
  \begin{sequentproof}
    \ax{P, Q, \dot{Q}^{(*)}}{\dot{P}^{(*)}}
    \un[Real,notL]{P, Q, \dot{Q}^{(*)}, (\dot{\Lnot P})^{(*)}}{false}
    \un[notR,andL]{}{\Lnot (P \Land Q \Land \dot{Q}^{(*)} \Land (\dot{\Lnot P})^{(*)})}
    \ax{\Lnot P, Q, \dot{Q}^{-(*)}}{(\dot{\Lnot P})^{-(*)}}
    \un[notL,Real]{P, Q, \dot{Q}^{-(*)}, \dot{P}^{-(*)}}{false}
    \un[notR,andL]{}{\Lnot (\Lnot P \Land Q \Land \dot{Q}^{-(*)} \Land \dot{P}^{-(*)})}
    \bi[pr:sAD&]{P}{\fBox[\ode{x}{f(x)}[Q]][P]}
  \end{sequentproof}
  \qed
\end{proof}

\subsection{Topological Properties}
\phantomsection
\label{appendix:topo-properties}

\subsubsection{Open egress formula.} Here we show the proof of axiom \lref{ax:EFO} 
for syntactically deciding open egress formulas, which characterize local egress 
properties of topologically open sets.

\begin{proof}[Proposition~\ref{prop:EFO}]
  The ``$\leftarrow$'' direction is direct.
  In the ``$\to$'' direction, we first introduce an initial state assumption $(x = y)$ using 
  \lref{cut} and \lref{Real}, followed by \lref{exL} to resolve the resulting existential 
  quantifier. Next, the negated progress formula $\Lnot (\dot{p}^{(*)} > 0)$ is moved 
  to the succedent and replaced by the local progress modality by an application of 
  \lref{notL} and \lref{ax:LP} respectively.
  \begin{sequentproof}[align]
    \ax{x = y, p > 0}{\fDia[\ode{x}{f(x)}[p > 0]][\bigcirc]}
    \un[notL,ax:LP]{x = y, p > 0, \Lnot(\dot{p}^{(*)}>0)}{false}
    \un[exL]{\exists y(x = y), p > 0, \Lnot(\dot{p}^{(*)}>0)}{false}
    \un[cut,Real]{p > 0, \Lnot(\dot{p}^{(*)}>0)}{false}
  \end{sequentproof}

  From there, an application of axiom \lref{ax:Cont} replaces $p > 0$ to its equivalent 
  diamond modality. The proof is completed with the application of axiom \lref{ax:Init}, 
  which equivalently replaces the diamond modality in the antecedent to its local 
  progress modality with initial state inclusion.

  \begin{sequentproof}[align]
    \ax*{x = y, p > 0, \fDia[\ode{x}{f(x)}[p > 0]][\bigcirc]}{\fDia[\ode{x}{f(x)}[p > 0]][\bigcirc]}
    \un[ax:Init]{x=y,\fDia[\ode{x}{f(x)}[p>0]][x \neq y]}{\fDia[\ode{x}{f(x)}[p > 0]][\bigcirc]}
    \un[ax:Cont]{x = y, p > 0}{\fDia[\ode{x}{f(x)}[p > 0]][\bigcirc]}
  \end{sequentproof}
  \qed
\end{proof}

\subsubsection{Conjunctions and disjunctions of formulas.}
Now we look at formulas made up of conjunctions, i.e., 
formulas of the form $P_{1} \Land P_{2} \Land \cdots \Land P_{n} \equiv \bigwedge^{n}_{i=1} P_{i}$, 
where the formulas $P_{i}$ are atomic. Following from Definition~\ref{def:egress-formula}, 
the egress formula of conjunction of formulas can be written as 
$(\bigwedge^{n}_{i=1} P_{i}) \Land \dot{(\Lnot(\bigwedge^{n}_{j=1} P_{j}))^{(*)}}$.
As we can see, in this current form, the axiom \lref{ax:EFO} cannot be applied to 
sub-formulas directly. The following lemma shows the egress formula of conjunctive 
formulas can be further decomposed to an equivalent form such that axiom 
\lref{ax:EFO} can be applied.

\begin{lemma}\label{lem:conjunction}
  For a logical formula of the form $\bigwedge^{n}_{i=1} P_{i}$, where $P_{i}$ is 
  an atomic formula, the following equivalence on its egress formula holds,
  \[(\bigwedge^{n}_{i=1} P_{i}) \Land \dot{(\Lnot(\bigwedge^{n}_{j=1} P_{j}))^{(*)}} \Liff \bigvee^{n}_{j=1} (\bigwedge^{n}_{i=1} P_{i} \Land (\Lnot \dot{P_{j}})^{(*)})\]
\end{lemma}
\begin{proof}
  The proof utilizes De Morgan's laws and distributive properties of conjunctions 
  over disjunctions.
  \begin{align*}
    (\bigwedge^{n}_{i=1} P_{i}) \Land \dot{(\Lnot(\bigwedge^{n}_{j=1} P_{j}))^{(*)}} 
    & \Liff (\bigwedge^{n}_{i=1} P_{i}) \Land \dot{(\bigvee^{n}_{j=1}\Lnot P_{j})^{(*)}} \\
    & \Liff (\bigwedge^{n}_{i=1} P_{i}) \Land (\bigvee^{n}_{j=1}(\Lnot \dot{P_{j}})^{(*)}) \\
    & \Liff \bigvee^{n}_{j=1} (\bigwedge^{n}_{i=1} P_{i} \Land (\Lnot \dot{P_{j}})^{(*)})
  \end{align*}
  \qed
\end{proof}

Using the above lemma we can decompose egress formulas with conjunctions, such that, 
axiom \lref{ax:EFO} can be applied to sub-formulas that define local egress properties 
of topologically open sets, in a divide and conquer fashion.

Similarly, egress formula for formulas made up of disjunctions, i.e., formulas of 
the form $P_{1} \Lor \cdots \Lor P_{n} \equiv \bigvee^{n}_{i=1} P_{i}$, are also 
of a different structure where axiom \lref{ax:EFO} cannot be applied directly on 
the sub-formulas.

\begin{lemma}\label{lem:disjunction}
  For logical formulas of the form $\bigvee^{n}_{i=1} P_{i}$, where $P_{i}$ is an 
  atomic formula, the following equivalence on its egress formula holds,
  \[(\bigvee^{n}_{i=1} P_{i}) \Land (\Lnot (\dot{\bigvee^{n}_{j=1} P_{i}}))^{(*)} \Liff \bigvee^{n}_{i=1} (P_{i} \Land (\bigwedge^{n}_{j=1} (\Lnot \dot{P_{j}})^{(*)}))\]
\end{lemma}
\begin{proof}
  The proof utilizes De Morgan's laws and distributive properties of logical connectives.
  \begin{align*}
    (\bigvee^{n}_{i=1} P_{i}) \Land (\Lnot (\dot{\bigvee^{n}_{j=1} P_{i}}))^{(*)} &\Liff (\bigvee^{n}_{i=1} P_{i}) \Land (\dot{\bigwedge^{n}_{j=1} \Lnot P_{i}})^{(*)} \\
    &\Liff \bigvee^{n}_{i=1} (P_{i} \Land (\bigwedge^{n}_{j=1} (\Lnot \dot{P_{j}})^{(*)}))
  \end{align*}
  \qed
\end{proof}

\section{Additional Examples}
\phantomsection
\label{appendix:add-examples}

Here we give some additional examples, these make up part of the experiment set from 
Section~\ref{sec:experiments}.


\begin{example}\label{example:circle} Two-dimensional ODE with circular invariant 
  region. Here $x^{2} + y^{2} \geq 1$ is indeed an invariant.
  \begin{align*}
    x^{2} + y^{2} \geq 1 \to [x' = x - y^{3}, y' = x^{3} + y] x^{2} + y^{2} \geq 1
  \end{align*}
\end{example}

\begin{example}\label{example:const} Invariant with two variables $x \geq 0 \Land y \geq 0$, 
  but one of them is constant in the ODE.
  \begin{align*}
    x \geq 0 \Land y \geq 0 \to [x' = x + y](x \geq 0 \Land y \geq 0) 
  \end{align*}
\end{example}

\begin{example}\label{example:open} Topologically open invariant, single variable.
  \begin{align*}
    1 - x > 0 \to \fBox[\ode{x}{-x}[1 - x \geq 0]][1 - x > 0]
  \end{align*}
\end{example}

\begin{example}[\cite{DBLP:journals/fmsd/SogokonMTCP22}]\label{example:wien-bridge}
  This example shows the Wien bridge oscillator model. In order to prove the model, 
  prior to applying \lref{pr:sAD} or \lref{pr:sAI}, a differential cut using \lref{ax:DC} is 
  required, in order to cut-in the actual invariant.
  \begin{align*}
    &1 - 2x^{2} \geq 0 \Land 1 - 3y^{2} \geq 0 \to \\ 
    &[x' = -x -\frac{1117}{500}y + \frac{439}{200}y^{3} - \frac{333}{500}y^{5}, y' = x + \frac{617}{500}y - \frac{439}{200}y^{3} + \frac{333}{500}y^{5}]x - 4y < 8
  \end{align*}
\end{example}

\end{document}